\documentclass[acmsmall,screen, nonacm]{acmart}

\usepackage{amsmath, amsthm, amssymb}
\usepackage[]{hyperref}
\usepackage[capitalise]{cleveref}
\usepackage[vlined, ruled, linesnumbered]{algorithm2e}

\usepackage{rotating}
\usepackage[T1]{fontenc}
\usepackage{booktabs}   %% For formal tables:
\usepackage{subcaption} %% For complex figures with subfigures/subcaptions
\usepackage{tablefootnote}
\usepackage{booktabs}
\usepackage{threeparttable}
\usepackage{hhline}
\usepackage{tabularray}
\usepackage{array}
\usepackage{cuted}
\usepackage{wrapfig}

\usepackage{bussproofs} % sequent calculus style proof tree

\usepackage{fancyvrb} % verbatim box for code
\usepackage{ stmaryrd } % lightning symbol
\usepackage{pifont}% http://ctan.org/pkg/pifont
\newif\ifdraft\drafttrue
\ifdraft
\let\oldmarginpar\marginpar
\renewcommand\marginpar[1]{\-\oldmarginpar[\raggedleft\tiny\color{blue} #1]{\raggedright\tiny\color{blue} #1}}
\newcommand{\feihe}[2]{\marginpar{#1}\textcolor{blue}{FH: #2 :HF}}
\newcommand{\zhilei}[1]{\color{blue} {ZLH: #1 :HZL} \color{black}}
\else
\newcommand{\zhilei}[1]{}
\newcommand{\feihe}[1]{}
\fi

\theoremstyle{definition}

\newtheorem{definition}{Definition}

\newtheorem{example}{Example}

\usepackage{tikz}
\usepackage{pgfplots}
\usetikzlibrary{patterns}
\usetikzlibrary{arrows.meta}

\newcommand{\toolname}{\textsc{Pinvice}}
\newcommand{\pmverify}{\textsc{PMVerify}}
\newcommand{\deagle}{\textsc{Deagle}}

\newcommand{\location}{\mathtt{Loc}}
\newcommand{\register}{\mathtt{Reg}}
\newcommand{\val}{\mathtt{Val}}

\newcommand{\threads}{\mathtt{Tid}}

\newcommand{\rulelabel}[1]{\footnotesize \textsf{(#1)}} % For rule names like (T-LET1)

\begin{document}

% \title{Efficient Robustness Checking for Non-volatile Memory Programs}
\title{Pinvice: Automated Safety Verification for Persistent Memory}

\author{Zhilei Han}
\orcid{0000-0001-9171-4997}
\affiliation{%
  \institution{School of Software, BNRist, Tsinghua University}
  % \streetaddress{P.O. Box 1212}
  \city{Beijing}
  \country{China}
  \postcode{100084}
}
\affiliation{%
  \institution{Key Laboratory for Information System Security, MoE}
  % \streetaddress{P.O. Box 1212}
  \city{Beijing}
  \country{China}
}
\email{hzl21@mails.tsinghua.edu.cn}

\author{Fei He}
\orcid{0000-0002-4266-875X}
\affiliation{%
  \institution{School of Software, BNRist, Tsinghua University}
  % \streetaddress{P.O. Box 1212}
  \city{Beijing}
  \country{China}
  \postcode{100084}
}
\affiliation{%
  \institution{Key Laboratory for Information System Security, MoE}
  % \streetaddress{P.O. Box 1212}
  \city{Beijing}
  \country{China}
}
\email{hefei@tsinghua.edu.cn}

% \renewcommand{\shortauthors}{Anonymous Authors}

\begin{abstract}
  Persistent memory (PMEM) promises data persistence and benefits many workloads such as databases and model training.  
  It is becoming increasingly important with continous support from recent advancements in industrial standards. 
  However, PMEM exhibit weak behaviour in terms of the writeback order due to the existence of cache.
  It requires great efforts from developers, and is extremely error-prone, to reason about and ensure consistency of the persistent memory state in the event of sudden system failure.
  While a few checkers exist given manual annotation of invariants,
  automated verification for PMEM is largely unexplored.
  In this paper, we propose the first method to automatically synthesize invariants and verify safety for multi-threaded programs running on PMEM.
  We describe an efficient operational model that allows reasoning about post-crash persistent memory state.
  Based on it, a rely-guarantee style proof system is proposed, which we then utilize to generate an optimized verification condition for the target invariants and the desired safety properties.
  The invariants are generated following the counterexample-guided inductive synthesis (CEGIS) framework,
  where we use a black-box approach based on decision tree  learner to iteratively refine a candidate model with counterexamples.
  The algorithm is implemented in a prototype tool \toolname{}.
  Experiments on benchmark collected from the literature show that \toolname{} is able to efficiently prove a wide variety of properties for PMEM programs. 
\end{abstract}



\maketitle

\section{Introduction}
\label{sec:intro}

With the proliferation of cloud computing, the industry has seen increasing demand for faster and more reliable access to data.
Persistent memory (a.k.a. PMEM, or non-volatile memory) is a kind of emerging high-speed, byte-addressable storage device that preserves its data upon system failure.
It also has generally lower latency than traditional persistent storages and larger capacity than DRAM, 
and can be directly accessed using standard store and load instructions.
% Compared to DRAM, it achieves similar access speed and guarantees data persistence. 
% It enables direct access to persistent data using standard load and store instructions, and thus avoids the overhead of OS system calls.
In recent years, it has been used in safety-critical systems where the persistency of data matters, such as databases~\cite{ongaroFastCrashRecovery2011,arulrajHowBuildNonVolatile2017, marathePersistentMemcachedBringing2017} and file systems~\cite{chenHiNFSPersistentMemory2018,kadekodiSplitFSReducingSoftware2019, kwonStrataCrossMedia2017,  zhuOctopusRDMAEnabledDistributed2021}, as well as accelerators for AI training, storage and HPC.

\begin{figure}
    \includegraphics[width=0.4\textwidth]{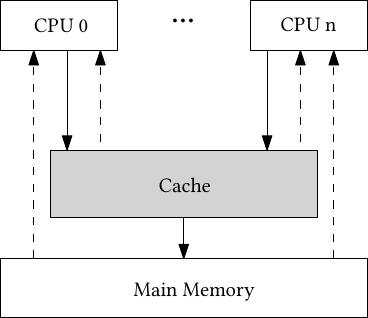}
    \caption{A demonstration of the abstracted memory hierarchy that are relevant to our discussions. It also shows the data flow, where memory store is solid and load dashed.}
    \label{fig:memory-hierarchy}
\end{figure}

However, PMEM also introduces new challenges for developers. 
Modern processors have cache system that buffers the values written to memory.
Figure~\ref{fig:memory-hierarchy} demonstrates the memory hierarchy relevant to our discussions.
In this abstracted hierarchy,
the main memory might be volatile (e.g. traditional DRAM), or non-volatile (e.g. PMEM devices accessed through CXL), and the intermediate layer could represent CPU cache or a heterogeneous, coherent cache managed by CXL.
Regardless of the actual setup, the dataflow shows that memory stores are first buffered in the cache, and then written back non-deterministically to the memory. 

When the main memory is volatile, the exact write-back order is irrelevant to program correctness, since cache system is usually transparent, and memory state is reset upon system failure.
% As a result, it is safe to assume that a store instruction takes effect immediately the moment it reaches the cache. 
On the other hand, for systems where the main memory is non-volatile, we must ensure that stores are written back in correct order.
Otherwise, data might be lost if some stores have not been committed to PMEM when the system fails.
Moreover, as persistent memory state is recoverable, the program might resume execution in an inconsistent state, which may lead to significant vulnerabilities. 

To clarify, the order in which stores are written back from the cache is dependent on the cache coherence protocol and persistency model of the underlying architecture.
Theoretically, a strong persistency model could be adopted where the write-back order exactly follows the exection order~\cite{pelleyMemoryPersistency2014}. 
Unfortunately, in recent years, several works have successfully formalized the Intel-x86~\cite{raadPersistencySemanticsIntelx862020,raadExtendingIntelx86Consistency2022,raadPersistenceSemanticsWeak2018,khyzhaTamingX86TSOPersistency2021, choRevampingHardwarePersistency2021} and ARMv8~\cite{raadWeakPersistencySemantics2019, choRevampingHardwarePersistency2021} persistency models which prescribes the write-back order, 
and they confirm that both architectures exhibit weak persistency behaviours.

\begin{figure}[ht]
    \includegraphics{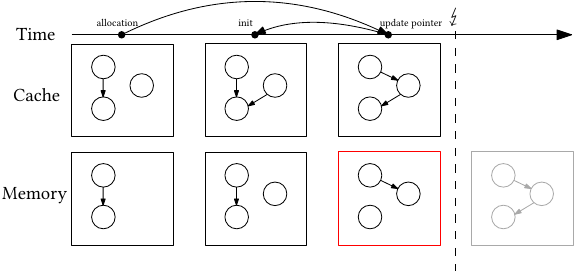}
    \caption{A possible execution when inserting a new node into a linked list. The arcs at the top depict the actual writeback order to memory. $\lightning$ signifies when the system fails. Upon recovery, the state in \textcolor{red}{red} is the observed memory state.}
    \label{fig:list-example}
\end{figure}

We illustrate the discussions above with an example here.
Consider insertion of a new node into a list, as depicted in~\cref{fig:list-example}.
The insertion is implemented by first preparing the new node, and then update next pointer of the list head atomically.
However, the two stores here might be written back to memory in reverse order, and result in a state where the original successor node is no longer reachable. 
This behaviour is unexpected and breaks the assumption on the data structure.

% Overall, persistent programming is an error-prone task.
In general, it cannot be expected that an existing program would successfully run on PMEM without modification. 
However, it is a somewhat error-prone task to develop programs running on PMEM,
since it is the responsibility of the developers to avoid corruption of data residing on PMEM,
% , since any inconsistency would persist across reboots. 
which requires a clear understanding of the details of persistency semantics.
Indeed, explicit persist instructions or primitives have been introduced to force a cache writeback. 
% Cache line write-back instructions can be used to constrain persist order. 
The Intel-x86 architecture, for instance, provides three such instructions: (1) cache line flush instruction \texttt{clflush}, (2) cache line optimized flush instruction \texttt{clflushopt}, and (3) cache line write back instruction \texttt{clwb},
while CXL provides global persistent flush (GPF). 
Nevertheless, the semantics of PMEM programs is still counter-intuitive, and it is difficult to ensure the correct behaviour of the programs by carefully placing explicit persist instructions like these without introducing significant overhead.

A considerable amount of research so far focuses on assisting the developers in correctly programming persistent memories.
% To assist developers in correctly programming NVMs, researchers primarily pursue two approaches.
High-level mechanisms such as \emph{transactions}~\cite{raadWeakPersistencySemantics2019, castroHardwareTransactionalMemory2019, gencCraftyEfficientHTMcompatible2020} 
and \emph{locks}~\cite{ boehmPersistenceProgrammingModels2016, izraelevitzFailureAtomicPersistentMemory2016, hsuNVthreadsPracticalPersistence2017, liuIDOCompilerDirectedFailure2018} have been developed to facilitate the development of PMEM programs, 
though these mechanisms often introduce considerable runtime overhead. 
On the other hand, a line of research focuses on dynamic bug detection for PMEM programs~\cite{liuCrossFailureBugDetection2020,liuPMTestFastFlexible2019,diFastFlexibleComprehensive2021,gorjiaraJaaruEfficientlyModel2021,fuWitcherSystematicCrash2021,chenEfficientlyDetectingConcurrency2022,
gorjiaraCheckingRobustnessWeak2022,
oliveiraHawkSetAutomaticApplicationAgnostic2025, huangDiscoveringLikelyProgram2024}. 

As for static checkers, Marmanis et al.~\cite{marmanisSMTBasedVerificationPersistency2023} recently develops a verifier for persistent invariants, while Han et al.~\cite{hanRobustnessVerificationChecking2025} proposes a method for verifying robustness~\cite{gorjiaraCheckingRobustnessWeak2022}, which is a sufficient condition for crash consistency.
However, analogous to many other memory consistency checking algorithms, these verifiers are underpinned by a declarative model, which requires a finite set of memory events, and thus relies on bounded model checking. 
As a result, both tools can not be used to reason about programs with unbounded loops.
% In particular, \cite{marmanisSMTBasedVerificationPersistency2023} further requires manual annotation of invariants, which is a complicated and onerous task for the users.

We are naturally motivated to develop a general, automated safety verification approach for persistent memory that mitigates the aforementioned limitations.
The first research question we attempt to answer in this paper is: given a specified safety property over the persistent memory state, can we check whether it always holds whenever a crash happens?
Following~\cite{chenUsingCrashHoare2015}, for some precondition $P$, postcondition $Q$, and safety property $R$, this goal could be written as

$$\{P\}~c~\{Q\}\{R\}$$

Note that in addition to functional correctness of the program on success termination (the Hoare triple $\{P\}~c~\{Q\}$), we need to addtionally reason about the condition $R$ that holds in case of a crash.
This is a reachability checking problem that has been proven to be decidable~\cite{abdullaDecidingReachabilityPersistent2021}, yet thus far, automated algorithm that could generate necessary proof arguments is still unexplored, which leads to our second research question: how to synthesize invariants for the safety checking problem on PMEM?

In this paper, we propose a safety verification algorithm for persistent memories. 
Since the persistent memory state can not be directly reasoned about, we first propose a simple and efficient operational model for persistent memories, where a set of auxiliary variables are introduced so that the memory state could be simulated by (volatile) program variables.
Based upon this, we leverage a rely-guarantee style reasoning method~\cite{owickiAxiomaticProofTechnique1976} for concurrent programs to generate optimized verification condition, which 
allows us to reduce the problem to finding valid invariants that satisfy certain constraints.
In particular, we encode the constraints so that they are in the form of constrained Horn clauses (CHCs) which has been studied thoroughly in the literature.

For invariant synthesis, we propose to use a counterexample-guided inductive synthesis (CEGIS) method to solve the CHCs. 
It leverages an efficient decision-tree learning algorithm to learn a candidate model from a set of samples. 
Counterexamples are generated from a spurious candidate, and we devise a method to generalize these counterexamples into interval samples, which enhances the learning performance.
The synthesizer iteratively learns and refines the model until valid invariants are found.

The proposed method has been implemented in a prototype tool called \toolname{}. 
On 20 programs collected from the literature, \toolname{} is able to successfully prove the safety of all programs. 
Compared to \pmverify{}~\cite{hanRobustnessVerificationChecking2025}, our method proves much more cases without producing any false positives.

In summary, our main contributions are:

\begin{enumerate}
    \item We enable automated safety verification for persistency by a simple and efficient operational model and its proof system. 
    \item We devise and implement the first automated safety checker for persistency, with optimized verification condition generation and an effective counterexample-guided invariant generation algorithm. 
    % \item We build an efficient data-driven solver that leverages interval samples to search for valid model for the invariants.
    \item The approach is implemented in a prototype tool~\toolname{}, and we conduct experiments on a set of benchmarks collected from the literature. Evaluation results show our method could solve a variety of problems automatically.
\end{enumerate}

The rest of the paper is organized as follows.
Section \ref{sec:overview} introduces the basic ideas with a motivating example. 
The operational model and proof system for PMEM programs is shown in Section \ref{sec:proof-sys}. 
Section \ref{sec:algorithm} then proposes the overall algorithm and explains its details. 
We discuss the decision tree learner in~\cref{sec:learning}. 
We report experimental results in Section \ref{sec:evaluation} and discuss related work in Section \ref{sec:related}. Finally, Section \ref{sec:conclusion} discusses limitations and future works, and concludes this paper.

\section{Motivating Example}
\label{sec:overview}

\begin{figure}[h]
\center
\begin{BVerbatim}[baseline=c, commandchars=\\\{\}]
x = 1;
\textcolor{blue}{persist x;}
y = 1;
\end{BVerbatim}
\quad$\parallel$\quad
\begin{BVerbatim}[baseline=c]
while (a != 1):
    a = y;
z = 1;
\end{BVerbatim}
\caption{A message passing example. All variables are initialized to 0.}
\label{fig:message-passing}
\end{figure}

\begin{figure}[t]
\center
\scriptsize % kind of a hack
\begin{BVerbatim}[baseline=c, commandchars=\\\{\}]
\(\{I\sb1: z = 1 \rightarrow x = 1 \land y = 0\}\)
x = 1;
\textcolor{blue}{persist x;}
\(\{I\sb2: z = 1 \rightarrow x = 1 \land x = 1 \land y = 0\}\)
y = 1;
\(\{I\sb3: z = 1 \rightarrow x = 1 \land x = 1 \land y = 1\}\)
\end{BVerbatim}
\quad$\parallel$\quad
\begin{BVerbatim}[baseline=c, commandchars=\\\{\}]
\(\{I\sb4: z = 1 \rightarrow x = 1 \land a = 1 \rightarrow y = 1\}\)
while (a != 1):
    \(\{I\sb5: z = 1 \rightarrow x = 1\}\)
    a = y;
    \(\{I\sb6: z = 1 \rightarrow x = 1 \land a = 1 \rightarrow y = 1\}\)
\(\{I\sb7: z = 1 \rightarrow x = 1 \land y = 1 \}\)
z = 1;
\(\{I\sb8: z = 1 \rightarrow x = 1 \land y = 1 \land z = 1\}\)
\end{BVerbatim}
\caption{A naive proof sketch of the example program following original Owicki-Gries~\cite{owickiAxiomaticProofTechnique1976} method.}
\label{fig:message-passing-og1}
\end{figure}

We give an overview of the problem and our solution with a motivating example. 
Consider the simple program in Figure~\ref{fig:message-passing}, which uses message  passing between two threads to ensure certain orderings.
Upon successful termination of program execution, it is expected to never observe a memory state such that $z = 1$ and $x = 0$.

However, if running on non-volatile main memories, we need to take  system failures into consideration.
When such event happens, only a part of stores have taken effects,
namely the stores that have been written back to the main memory before system failure.
This behaviour of cache system (see Figure~\ref{fig:memory-hierarchy}) is irrelevant for traditional volatile memories, where memory states are not persisted upon system failure, yet it causes havoc for PMEM since the recovered program might continue execution from an inconsistent and unexpected state.
To mitigate, it is thus necessary to constrain the write-back order. 
In our example, the instruction \texttt{persist x} is used to force all pending stores to location \texttt{x} be written back.
Otherwise, it is possible to observe the aforementioned "bad" state.

We could specify our expectation as a safety property $\phi \triangleq z = 1 \rightarrow x = 1$.
Unlike typical safety properties that specify correctness in terms of  reachable program states, 
here we are concerned about correctness of the \emph{recovered} program state.
Therefore, the property $\phi$ should be interpreted on the non-volatile memory state, and is supposed to hold whenever a crash happens and the program is recovered. 
In other words, it's a property of the non-volatile memory state that holds at all program locations.

A few existing works have explored verification of properties like $\phi$ and can be broadly classified into two categories.

\paragraph{Declarative methods}

Intuitively, we could prove correctness of the example program in~\cref{fig:message-passing} as follows: Suppose after recovery, a non-volatile memory state where $z = 1$ is observed, then the second thread must have been successfully executed before system failure.
The termination of the while loop entails that the instruction \texttt{y = 1} \emph{happens before} the last \texttt{a = y}. 
According to program order, this ensures that the instruction \texttt{persist x} must have taken effects, and thus \texttt{x = 1} must have persisted. That is, $z = 1 \rightarrow x = 1$ must hold.

The reasoning above is based on event orders between memory operations.
While we only present an informal proof here, the ordering constraints could be formalized in a declarative manner with event order graph and persistency model (e.g.~\cite{raadPersistencySemanticsIntelx862020,raadWeakPersistencySemantics2019}).
The verifiers \pmverify{}~\cite{hanRobustnessVerificationChecking2025} and~\cite{marmanisSMTBasedVerificationPersistency2023} follows this method. 
We argue that while this declarative approach is straightforward, it presents significant challenges for automation and struggles for more complicated programs with loops,
due to its reliance on loop unrolling to obtain a finite set of memory events. 
In fact, we have tested \pmverify{} and it could not solve the example in~\cref{fig:message-passing} as the program is unbounded.
% In general, 

\paragraph{Operational methods}

Correctness could also be proved by an axiomatic system such as the Owicki-Gries (OG) method for concurrent programs.
As an example, figure~\ref{fig:message-passing-og1} depicts a straightforward but incorrect OG proof for the program in~\cref{fig:message-passing}, in which $z = 1 \rightarrow x = 1$ is derived at all program locations. 
At first glance, the reasoning seems rigid, as the invariants $I_1$ to $I_8$ forms valid Hoare triples (assuming all variables are initalized to 0).
We could also validate the non-interference of the proofs of the two threads.
However, the proof is spurious as it is also valid if we regard the \texttt{persist x} instruction as an no-op, which leads to a false negative.

We attempt to tackle the problem from a similar angle, by leveraging an operational approach.
Indeed, a few works have proposed alternative logics for this purpose~\cite{raadPersistentOwickiGriesReasoning2020,bilaViewBasedOwickiGries2022,vindumSpireaMechanizedConcurrent2023}, which can be used to manually prove correctness, but in this paper we aim to enable automation.
Specifically, we attempt to adapt the Owicki-Gries system for persistency-relevant reasoning.
The problem of the proof in~\cref{fig:message-passing-og1} is that Owicki-Gries reasoning per se is for proving safety properties of concurrent programs where the program state is assumed to be volatile memory state.
Therefore, it could not be directly applied to reason about non-volatile memory states.
The proof in~\cref{fig:message-passing-og1} also does not take the non-determinism of cache writeback into account.

To solve the problem, we propose a simple and effective variant of the proof system that allows reasoning about non-volatile memory states with auxiliary variables.
Figure~\ref{fig:message-passing-og2} demonstrate our basic idea.
Note that for each shared variable $x$, we introduce a copy of it, $x'$, for its current value in non-volatile memory,
while the original variable $x$ is for the latest store value buffered in the cache, which is also what all the threads observe.

\begin{figure*}[t]
\center
\begin{BVerbatim}[baseline=c, commandchars=\\\{\}]
\(\{I\sb1: I\}\)
x = 1;
\(\{I\sb2: I \land x = 1\}\)
\textcolor{blue}{persist x;}
\(\{I\sb3: I \land x\sp\prime = 1\}\)
y = 1;
\(\{I\sb4: I\}\)
\end{BVerbatim}
\quad$\parallel$\quad
\begin{BVerbatim}[baseline=c, commandchars=\\\{\}]
\(\{I\sb5: I \land a = 1 \rightarrow y = 1\}\)
while (a != 1):
    \(\{I\sb6: I\}\)
    a = y;
    \(\{I\sb7: I \land a = 1 \rightarrow y = 1\}\)
\(\{I\sb8: I \land y = 1 \}\)
z = 1;
\(\{I\sb9: I \}\)
\end{BVerbatim}
\caption{The correctness proof of the example program following our proposed model, where $I \triangleq x' = 1 \rightarrow x = 1 \land z' = 1 \rightarrow z = 1 \land y = 1 \rightarrow x' = 1 \land z = 1 \rightarrow x' = 1 \land z' = 1\rightarrow x' = 1$ .}
\label{fig:message-passing-og2}
\end{figure*}

To model the behaviour of cache, we specify that the value of $x'$ could be updated to $x$ non-deterministically at any time during program execution.
On the logical level, this is represented by an additional \emph{stability} constraint on invariants $I_1$ to $I_9$, that if any copy $x'$ is substituted by $x$, the invariants should still hold.
% The instruction \texttt{persist x} then has the same effects as an assignment $x_p = x$.
The details of our proof system is given in Section 3. 

\paragraph{Invariant Synthesis}

While previous work~\cite{marmanisSMTBasedVerificationPersistency2023} has explored how to \emph{verify} a given invariant,
it is error-prone and difficult to specify the invariants such as $I_1$ to $I_9$ manually.
In this paper, we aim to automatically \emph{synthesize} these invariants.
Since our proof system is analogous to traditional Owicki-Gries reasoning, the constraints on the unknown invariants could also be encoded into verification conditions.
Figure~\ref{fig:message-passing-encoding} shows a valid encoding of the example program.
In particular, the encoding are constrained Horn clauses which has been thoroughly studied in recent years.
Moreover, the verification condition generator is tailored for non-volatile memories and produces efficient encodings by reducing redundant clauses.

To find a valid model for the invariants, we take advantage of recent advances in counterexample-guided invariant synthesis and data-driven approaches.
The details of the algorithm in given in~\cref{sec:algorithm} and~\cref{sec:learning}.

\section{Proof System}

\label{sec:proof-sys}

\paragraph{Program Representation}
For simplicity, we study a minimal imperative concurrent language that assumes a set of locations $\location$ (written as shared variables \textit{x, y, z} etc.) on the main (non-volatile) memory, a set of values $\val$,
and a finite set of registers $\register$ (written as local  variables \textit{a, b} etc.). 
The syntax of this language is demonstrated in~\cref{fig:language},
where $\threads$ is a finite set of identifiers that signify different threads, and $e$ is any interpreted expression over $\val$ and $\register$.
As standard, $P = c_1 \parallel c_2 \parallel \ldots$ is used as a shorthand for thread interleaving.

\begin{figure}
  
\begin{align*}
    c ::=~&\textbf{skip} \mid \textbf{while}(e)~c~\mid \textbf{if}(e)~c_1~\textbf{else}~c_2 \mid \textbf{assume}~e \mid \\
        & a = \textbf{CAS}(x, e_1, e_2) \mid a = \textbf{FAA}(x, e) \mid\\
        &c_1;c_2 \mid x = e \mid a = e \mid a = x \mid \textbf{persist}~x \\
    P ::=~&Tid\rightarrow c
\end{align*}

  \caption{A simple concurrent programming language}
  \label{fig:language}
\end{figure}

The sequential fragment includes common constructs of loops,  conditionals, sequential compositions, assignments and also memory loads and stores. 
The \textbf{CAS} (compare-and-swap) and \textbf{FAA} (fetch-and-add) are so-called read-modify-write (RMW) atomic instructions.
The instruction $a = \mathbf{CAS}(x, e_1, e_2)$ compares value of $x$ with $e_1$, and set $x$ to $e_2$ and $a$ to 1 if equivalent. Otherwise, $a$ is set to 0 and $x$ is unmodified.
The instruction $a = \mathbf{FAA}(x, e)$ increments $x$ by $e$, and assign the old value of $x$ to $a$.
The \textbf{persist} instruction is an abstraction of cache drain instructions present in different architectures (e.g. \texttt{clflush} and GPF).
Without loss of generality, we assume the \textbf{persist} instruction work at the granularity of locations (variables) instead of cache lines, and forces the stores to the given location that are buffered in the cache be written back to main memory.

\subsection{Operational Semantics}

\label{sec:semantics}

Intuitively, to characterize the state of such persistency-releveant programs, a triple of valuations $(s, s_c, s_p)$ is needed, where $s \in \threads \rightarrow \register \rightarrow \val$ represents the local state of each thread, and $s_c, s_p \in \location \rightarrow \val$ represent the cache and shared (non-volatile) main memory, respectively.
For any location $x \in \location$, $s_c(x)$ is the buffered value of $x$ as observed by all the threads, while $s_p(x)$ is the actual value of $x$ residing on the main memory.

For convenience, we use auxiliary variables to simulate and get rid of the memory state $s_p$.
Specifically, we introduce a fresh variable $x'$ for each $x \in \location$. 
We denote the set of such locations as $\location'$.
A single shared state $s_c \in (\location \cup \location') \rightarrow \val$ over all shared variables and their copies is then sufficient.
It is trivial to prove that introducing auxiliary variables does not alter the behaviour of program execution.
% small-step 

\begin{figure}[t]
% \begin{flalign*}
\large
$\frac{}
{
(\textbf{skip}, (s, s_c)) \rightarrow (\emptyset, (s, s_c))
}
~\rulelabel{SKIP}$
\quad
$\frac{s(e) \neq 0}
{(\textbf{while}(e)~c, (s, s_c)) \rightarrow (c; \textbf{while}(e)~c, (s, s_c))}
~\rulelabel{WHILE-T}$
\\[1.5ex]
$
\frac{s(e) = 0}
{(\textbf{while}(e)~c, (s, s_c)) \rightarrow (\emptyset, (s, s_c))}
~
\rulelabel{WHILE-F}$
\quad
$
\frac{s(e) \neq 0}
{(\textbf{if}(e)~c_1~\textbf{else}~c_2, (s, s_c)) \rightarrow (c_1, (s, s_c))}
~
\rulelabel{IF-T}$
\\[1.5ex]
$
\frac{s(e) = 0}
{(\textbf{if}(e)~c_1~\textbf{else}~c_2, (s, s_c)) \rightarrow (c_2, (s, s_c))}
~
\rulelabel{IF-F}$
\quad
$
\frac{s(e) \neq 0}
{(\textbf{assume}(e), (s, s_c)) \rightarrow (\emptyset, (s, s_c))}
~
\rulelabel{ASSUME}$
\\[1.5ex]
$
\frac{(c_1, (s, s_c)) \rightarrow (c_1', (s', s_c'))}
{(c_1;c_2, (s, s_c)) \rightarrow (c_1';c_2, (s', s_c'))}
~
\rulelabel{SEQ1}$
\quad
$
\frac{(c_1, (s, s_c)) \rightarrow (\emptyset, (s', s_c'))}
{(c_1;c_2, (s, s_c)) \rightarrow (c_2, (s', s_c'))}
~
\rulelabel{SEQ2}$
\\[1.5ex]
$
\frac{s(e) = v}
{(x = e, (s, s_c)) \rightarrow (\emptyset, (s, s_c[x \mapsto v]))}
~
\rulelabel{STORE}$
\quad
$
\frac{s(e) = v}
{(a = e, (s, s_c)) \rightarrow (\emptyset, (s[a \mapsto v], s_c))}
~
\rulelabel{ASSIGN}$
\\[1.5ex]
$
\frac{s_c(x) = v}
{(a = x, (s, s_c)) \rightarrow (\emptyset, (s[a \mapsto v], s_c))}
~
\rulelabel{LOAD}$
\quad
$
\frac{s_c(x) = v}
{(\textbf{persist}~x, (s, s_c)) \rightarrow (\emptyset, (s, s_c[x' \mapsto v]))}
~
\rulelabel{PERSIST}$
\\[1.5ex]
$\frac{s(e_1) = s_c(x) = v, s(e_2) = v'} 
{(a = \textbf{CAS}(x, e_1, e_2), (s, s_c)) \rightarrow (\emptyset, (s[a \mapsto 1], s_c[x \mapsto v']))}
~
\rulelabel{CAS-T}$
\\[1.5ex]
$\frac{s(e_1) \neq s_c(x) } 
{(a = \textbf{CAS}(x, e_1, e_2), (s, s_c)) \rightarrow (\emptyset, (s[a \mapsto 0], s_c))}
~
\rulelabel{FAA}$
\quad
$\frac{s(e) = v, s_c(x) = v'} 
{(a = \textbf{FAA}(x, e), (s, s_c)) \rightarrow (\emptyset, (s[a \mapsto v], s_c[x \mapsto v + v']))}
~
\rulelabel{CAS-F}$
\\[1.5ex]
$\frac{x \in \location, s_c(x) = v}
{(c, (s, s_c)) \rightarrow (c, (s, s_c[x' \mapsto v]))}
~
\rulelabel{NONDET}$
% \end{flalign*}
  \caption{Small-step transition rules for a sequential program $c$}
  \label{fig:small-step-semantics}
\end{figure}

The small-step operational model of a single thread program $c$, where the states range over $(\register \rightarrow \val \times (\location \cup \location') \rightarrow \val)$, is given in~\cref{fig:small-step-semantics}.
Most instructions manipulate the state following standard operational semantics, and leave the values of $\location
'$ untouched. 
Since values of shared variables could be written back from cache non-deterministically, we have the \textsf{NONDET} rule where the latest value of a random shared variable $x \in \location$ is persisted by updating the corresponding copy $x'$.
Note that the writeback happens randomly and might lead to out-of-order persistency for different locations, but  per-location coherence is maintained since only the latest value is recorded in the state.
The semantics of $\textbf{persist}~x$ instruction is characterized by the \textsf{PERSIST} rule, and it basically triggers a cache writeback on $x$ immediately.

Finally, the transition for a concurrent program $P$ is then defined by the \emph{interleaved transitions} of its components.

\begin{equation*}
  \frac{i \in dom(s), s(i) = s_i, (s_i, s_c) \rightarrow (s_i', s_c')}{(s, s_c) \xrightarrow{i} (s[i \mapsto s_i'], s_c')} \tag{PAR}
\end{equation*}

\paragraph{Discussions} Readers familiar with weak memory models (WMM) might have noticed that our formalism implicitly assumes sequential consistency (SC~\cite{lamportHowMakeMultiprocessor1979}). 
While it is straightforward to extend the semantics to WMM (e.g. using the already established Px86 memory subsystem~\cite{raadPersistencySemanticsIntelx862020} for TSO), we avoid complication here by assuming an architecture-independent language-level model. 
We also note that memory consistency is largely orthogonal to the post-crash safety verification problem in this paper, and that a lot of persistent memory applications developed in the literature just assume an underlying SC model (e.g.~\cite{friedmanPersistentLockfreeQueue2018, zurielEfficientLockfreeDurable2019}).

With semantics established above, the notion of \emph{reachability} follows. It also follows that the post-crash safety requirements can be specified using the auxiliary variables in $\location'$. 

\begin{definition}[Reachability]
  A state $(s, s_c) \in (\register \rightarrow \val \times (\location \cup \location') \rightarrow \val)$ is \emph{reachable}, iff there exists a finite trace of the program $(s_0, s_{c, 0}) \xrightarrow{i_1} (s_1, s_{c,1}) \xrightarrow{i_2} \ldots \xrightarrow{i_n} (s, s_c)$ where $s_0, s_{c, 0}$ are some designated initial states.

\end{definition}
\begin{definition}[Safety]
  
  Suppose $\phi(\overrightarrow{x})$ is a predicate over $\location$, then program $P$ is \emph{safe} with respect to $\phi$ if for any reachable state $(s, s_c)$ of $P$, $s_c \models \phi[\overrightarrow{x'/x}]$ holds.
  \label{def:safety}
\end{definition}

A well-known method for safety verification is to find an appropriate \emph{invariant} that over-approximates the reachable states and also entails the desired properties.
Synthesizing invariants typically requires a step further by defining an axiomatic proof system (e.g. Hoare Logic) for reasoning and verification condition generation. We shall introduce a system for this purpose in the next section.

\subsection{Axiomatic System}

We now present the program logic used for invariant generation. It is a variant and descendent of the Owicki-Gries~\cite{owickiAxiomaticProofTechnique1976} reasoning method for concurrrent program, presented in the rely-guarantee style.

In this system correctness proof is compositional by deriving a quintuple for each individual thread. The quintuple is in the form of $R, G \vdash \{P\}~c~\{Q\}$ where $P, Q$ are pre-/post-condition respectively. $R$ is a set of formulas that must not be invalidated by other threads, otherwise the proof might not hold. $G$ is a set of guarded memory stores $(x, e, \mathbb{G})$ which represents the memory locations that might be modified.

More specifically, the quintuple signifies that:

\begin{itemize}
    \item Upon successful temination, $\{P\}~c~\{Q\}$ forms a valid Hoare triple.
    \item $c$ could only write into the memory locations in $G$.
    \item $\{P\}~c~\{Q\}$ still holds if $c$ is executed in parallel with any other threads, as long as $R$ is preserved. In other words, the proofs of individual threads do not interfere.
\end{itemize}

The non-interference requirement above is crucial for correctness of Owicki-Gries reasoning, as it enables compositional verification where we could prove a specification for each thread separately.
The requirement can be formalized as follows:

\begin{definition}[Non-interference]
$R_1, G_1$ and $R_2, G_2$ are non-interfering, if and only if 

\begin{enumerate}
    \item $\forall (x, e, \mathbb{G}) \in G_1, \forall R \in R_2, R\land \mathbb{G}\rightarrow R[e/x]$ 
    \item $\forall (x, e, \mathbb{G}) \in G_2, \forall R \in R_1, R\land \mathbb{G}\rightarrow R[e/x]$ 
\end{enumerate}
\label{def:non-interference}
\end{definition}

However, non-interference alone is not sufficent to model the semantics in~\cref{fig:small-step-semantics}. 
We need to define a \emph{stability} requirement for formulas to model the \textsf{NONDET} rule. 
All formulas used in a correctness proof are supposed to be stable (i.e. $P, Q$ and all formulas in $R$ must be stable), since the non-deterministic writeback can not be axiomized by a Hoare rule.
The stability requirement basically states that all the predicates used in the proof must be an over-approximation in terms of memory states. 

\begin{definition}[Stability]
    A first order formula $\phi$ over $\location \cup \location'$ is stable if
    \[
    \forall x \in \location, \phi \rightarrow \phi[x/x']
    \] 
    \label{def:stability}
\end{definition}

Finally, the proof rules of the system are demonstrated in~\cref{fig:proof-rule}.
Most derivation rules (e.g. for loops, conditionals etc.) are standard as in Hoare Logic. 
Note that the PERSIST rule does not update $G$. 
This is because during program execution, only the values in cache (the variables in $\location$) are read.
It is thus redundant to record updates to main memory state (the variables in $\location'$) in the quintuple.
 
\begin{figure*}

% --- SKIP Rule ---
\begin{prooftree}
  \AxiomC{}
  \RightLabel{(SKIP)}
  \UnaryInfC{$\{P\}, \emptyset \vdash \{P\}~\mathbf{skip}~\{P\}$}
\end{prooftree}
\bigskip

% --- ASSUME Rule ---
\begin{prooftree}
  \AxiomC{$P \land e \rightarrow Q$}
  \RightLabel{(ASSUME)}
  \UnaryInfC{$\{P, Q\}, \emptyset \vdash \{P\}~\mathbf{assume}~e~\{Q\}$}
\end{prooftree}
\bigskip
% --- STORE Rule ---
\begin{prooftree}
  \AxiomC{$P \rightarrow Q[e/x]$}
  \RightLabel{(STORE)}
  \UnaryInfC{$\{P, Q\}, \{(x, e, P)\} \vdash \{P\}~x = e~\{Q\}$}
\end{prooftree}
\bigskip

% --- LOAD Rule ---
\begin{prooftree}
  \AxiomC{$P \rightarrow Q[x/a]$}
  \RightLabel{(LOAD)}
  \UnaryInfC{$\{P, Q\}, \emptyset \vdash \{P\}~a = x~\{Q\}$}
\end{prooftree}
\bigskip

% --- ASSIGN Rule ---
\begin{prooftree}
  \AxiomC{$P \rightarrow Q[e/a]$}
  \RightLabel{(ASSIGN)}
  \UnaryInfC{$\{P, Q\}, \emptyset \vdash \{P\}~x = e~\{Q\}$}
\end{prooftree}
\bigskip

% --- FAA Rule ---
\begin{prooftree}
  \AxiomC{$P \rightarrow Q[x/a, x+e/x]$}
  \RightLabel{(FAA)}
  \UnaryInfC{$\{P, Q\},\{x, x+e, P\} \vdash \{P\}~a=\mathbf{FAA}(x, e)~\{Q\}$}
\end{prooftree}
\bigskip

% --- SEQ Rule ---
\begin{prooftree}
  \AxiomC{$ R_1, G_1 \vdash \{P\}~c_1~\{R\}$}
  \AxiomC{$ R_2, G_2 \vdash \{R\}~c_2~\{Q\}$}
  \RightLabel{(SEQUENCE)}
  \BinaryInfC{$ R_1 \cup R_2, G_1 \cup G_2  \vdash \{P\}~c_1; c_2~\{Q\}$}
\end{prooftree}
\bigskip

% --- IF Rule ---
\begin{prooftree}
  \AxiomC{$R, G \vdash \{P \wedge e = 0\}~c_1~\{Q\}$}
  \AxiomC{$R, G \vdash \{P \wedge e \neq 0\}~c_2~\{Q\}$}
  \RightLabel{(IF)}
  \BinaryInfC{$ \{P\} \cup R, G  \vdash \{P\}~\mathbf{if}(e)~c_1~\mathbf{else}~c_2~\{Q\}$}
\end{prooftree}
\bigskip

% --- CAS Rule ---
\begin{prooftree}
  \AxiomC{$P \land x \neq e_1 \rightarrow Q[0/a]$}
  \AxiomC{$P \land x = e_1 \rightarrow Q[1/a, e_2/x]$}
  \RightLabel{(CAS)}
  \BinaryInfC{$ \{P, Q\}, \{(x, e_2, P \land x = e_1)\}  \vdash \{P\}~a=\mathbf{CAS}(x, e_1, e_2)~\{Q\}$}
\end{prooftree}
\bigskip

% --- WHILE Rule ---
\begin{prooftree}
  \AxiomC{$P \wedge e = 0 \rightarrow Q$}
  \AxiomC{$ R, G  \vdash \{P \wedge e \neq 0\}~c~\{P\}$}
  \RightLabel{(WHILE)}
  \BinaryInfC{$ R \cup \{Q\}, G  \vdash \{P\}~\mathbf{while}(e)~c~\{Q\}$}
\end{prooftree}
\bigskip

% --- PERSIST Rule ---
\begin{prooftree}
  \AxiomC{$P \rightarrow Q[x/x']$}
  \RightLabel{(PERSIST)}
  \UnaryInfC{$ \{P, Q\}, \emptyset \vdash \{P\}~\mathbf{persist}~x~\{Q\}$}
  \label{proofrule:flush}
\end{prooftree}
\bigskip

% --- CONSEQ Rule ---
\begin{prooftree}
  \AxiomC{$P \rightarrow P'$}
  \AxiomC{$Q' \rightarrow Q$}
  \AxiomC{$R' \subseteq R$}
  \AxiomC{$G' \subseteq G$}
  \AxiomC{$R', G' \vdash \{P'\}~c~\{Q'\}$}
  \RightLabel{(CONSEQUENCE)}
  \QuinaryInfC{$ \{P, Q\} \cup R, G \vdash \{P\}~c~\{Q\}$}
\end{prooftree}
\bigskip

% --- PARALLEL Rule ---
\begin{prooftree}
  \AxiomC{$R_1, G_1$ and $R_2, G_2$ are non-interfering}
  \AxiomC{$R_1, G_1 \vdash \{P_1\}~c_1~\{Q_1\}$}
  \AxiomC{$R_2, G_2 \vdash \{P_2\}~c_2~\{Q_2\}$}
  \RightLabel{(PAR)}
  \TrinaryInfC{$ \{Q\} \cup R_1 \cup R_2, G_1 \cup G_2 \vdash \{P_1 \land P_2\}~c_1~\parallel~c_2~\{Q\}$}
\end{prooftree}
\bigskip

\caption{Proof rules for reasoning. Non-interference is defined in~\cref{def:non-interference}.}
\label{fig:proof-rule}
\end{figure*}

% \subsection{Correctness Proof}
\paragraph{Correctness Proof}

Suppose the safety property we want to validate is $\phi$.
Per~\cref{def:safety}, we need to ensure the main memory state satisfies $\phi$ whenever a system failure occurs.
% With our simulation-based model, this is equivalent to proving $\phi[\overline{x/x_p}]$ at all program locations.
In other words, to leverage the proof system, we could derive the quintuple $R, G \vdash \{P\}~C~\{\top\}$\footnote{The postcondition characterizes states upon successful termination, therefore is irrelevant to the specified safety property.} from some precondition $P$, such that
\(
\forall r \in R, r \rightarrow \phi[\overrightarrow{x/x'}]
\).
For instance, the derivation in~\cref{fig:message-passing-og2} proves $I$ holds at all program locations, which entails the desired property.

In that case, formulas in $R$ (e.g. $I_1$ to $I_9$ in~\cref{fig:message-passing-og2}) form the proof witness, and function as location \emph{invariants}.
The problem of safety verification on non-volatile main memory could then be reduced to finding such valid invariants.

\paragraph{Comparisons}

We compare the proof system used here with some existing logics for reasoning about persistency. 
Firstly, the famous Crash Hoare Logic (CHL)~\cite{chenUsingCrashHoare2015} for file systems is similarly based on Hoare Logic.
It introduces an additional postcondition (crash condition) to a standarad Hoare triple for intermediate states when a crash happens before termination.
However, it does not discuss how these crash conditions are obtained, and simply relies on some primitives that are assumed to be proven.
It also does not support multi-threaded programs and sync primitives (e.g. \textbf{fsync}).

On the other hand, the POG proof system~\cite{raadPersistentOwickiGriesReasoning2020} is the first logic system to reason about non-volatile memory state, and is also based on the Owicki-Gries reasoning method.
However, for each variable $x$, it introduces two copies $x_s$ and $x_p$, which are the \emph{synchronous} and \emph{asynchronous} version respectively.
POG is proposed for the Intel-x86 architecture, so the asynchronous version and corresponding constraints are introduced to model the case where flush instructions are asynchronous (i.e. where flushes can be reordered with other instructions).
We do not follow this approach because introducing two copies of variables are redundant even on architecture where flushes might be asynchronous (e.g. Intel-x86).
It has been proven~\cite{khyzhaTamingX86TSOPersistency2021} that programs with asynchronous flushes have equivalent set of reachable states to synchronous ones.
For safety verification, this entails that we could assume \textbf{persist} instructions are synchronous without loss of generality,
which facilitates reasoning and allows us to avoid the complications in POG.
This also allows us to produce generally smaller formulas that are easier to solve.

Moreover, there are some fully mechanized logics for persistency, such as \textsc{Pierogi}~\cite{bilaViewBasedOwickiGries2022} and \textsc{Spirea}~\cite{vindumSpireaMechanizedConcurrent2023}, but they introduce even more complication (e.g. modal operators) for expressiveness. 
Since our goal is to automate invariant generation, we opt for a simpler underlying logic.  

% \zhilei{Maybe another example here?}

\section{Overall Algorithm}
\label{sec:algorithm}

Based on the proof system in~\cref{sec:proof-sys}, we propose an algorithm that automatically checks program correctness by synthesizing valid invariants.
The algorithm framework is given in Algorithm~\ref{alg:overall}.

\begin{algorithm}[t]
    \SetKwInOut{Input}{input}
    \SetKwInOut{Output}{output}
    % \SetKwFunction{FBLearner}{BoundedLearner}
    % \SetKwFunction{FSpeculate}{SpeculatePositiveBounded}
    \Input{ A program $P$ running on non-volatile memory. Specification $\phi$}
    \Output{ If $P$ is correct w.r.t $\phi$.}
    \BlankLine
    $\psi \leftarrow \mathtt{VCGen}(P, \phi)$;   

    $\mathsf{M} \leftarrow \lambda I.\top$; \label{line:model-initialization}

    $\mathsf{S} \leftarrow (\emptyset, \emptyset, \emptyset)$;

    \While{$\mathsf{M} \nvDash \psi$}{ \label{line:while}

        $ce \leftarrow \mathtt{CEGen}(\mathsf{M}, \psi)$;
        % Generate sample from counterexample, update $\mathsf{S}$

        $\mathsf{S} \leftarrow \mathsf{S} \cup \mathtt{Generalize}(\mathsf{ce})$; \label{line:generalization}

        $\mathsf{M} \leftarrow \mathtt{Learner}(\mathsf{S})$;

        \If{$\mathsf{M} = \texttt{Nil}$} {
            \Return{\texttt{false}}
        }
    }
    \Return{\texttt{true}}

    \caption{Framework of safety verification algorithm for PMEM programs.}
    \label{alg:overall}
\end{algorithm}

\subsection{Verification Condition}

The routine $\mathtt{VCGen}$ generates verification condition (VC) from the input program and safety property.
Specifically, it introduces a predicate placeholder $I_i$ for the invariant of each location $i$ in the control-flow graph.
Without loss of generality, we assume that the arity of all predicates $I_i$ is $|\register \cup \location \cup \location'|$, and denote it as the term $I_i(\overrightarrow{x, a, x'})$ in the formula.

\begin{example}
A complete encoding of the verification condition for the example program in~\cref{fig:message-passing} is given in~\cref{fig:message-passing-encoding}.
The formula $\psi$ consists of a set of constrained Horn clauses that correspond to either
\begin{itemize}
    \item The precondtion (initialization),
    \item Validity of Hoare triples (following the axioms in~\cref{fig:proof-rule}),
    \item Non-interference requirement (per~\cref{def:non-interference}),
    \item Stability requirement (per~\cref{def:stability}), or
    \item Safety (per~\cref{def:safety})
\end{itemize} 

The size of the encoded formula is in worst case quadratic w.r.t. the size of the program and linear w.r.t. $|\location|$.

\label{example:complete-vc}
\end{example}

The correctness of the example program can be verified by deciding satisfiability of $\psi$, namely finding a model for the predicates $I_1$ to $I_9$.
For instance, the invariants presented in~\cref{fig:message-passing-og2} is a valid model for these predicates.
Therefore, we can verify that the program is safe w.r.t. the safety property $z = 1 \rightarrow x = 1$.

\begin{figure*}
    \centering
\begin{minipage}{\linewidth}
\begin{align*}
\psi &\triangleq x = y = z = a = x' = y' = z' = 0 \rightarrow I_1(x, y, z, a, x', y', z') \tag{Initialization} \\
&\land x = y = z = a = x' = y' = z' = 0 \rightarrow I_6(x, y, z, a, x', y', z') \\
&\land I_1(x, y, z, a, x', y', z') \land x' = 1 \rightarrow I_2(x', y, z, a, x', y', z') \tag{Validity}\\
&\land I_2(x, y, z, a, x', y', z') \land x'' = x \rightarrow I_3(x, y, z, a, x'', y', z') \\
&\land \ldots \\
&\land I_8(x, y, z, a, x', y', z') \land z' = 1 \rightarrow I_9(x, y, z', a, x', y', z') \\
&\land I_1(x, y, z, a, x', y', z') \land I_8(x, y, z, a, x', y', z') \rightarrow I_1(x, y, 1, a, x', y', z') \tag{Non-interference}\\
&\land I_2(x, y, z, a, x', y', z') \land I_8(x, y, z, a, x', y', z') \rightarrow I_2(x, y, 1, a, x', y', z') \\
&\land \ldots \\
&\land I_9(x, y, z, a, x', y', z') \land I_1(x, y, z, a, x', y', z') \rightarrow I_9(1, y, z, a, x', y', z') \\
&\land I_9(x, y, z, a, x', y', z') \land I_3(x, y, z, a, x', y', z') \rightarrow I_9(x, 1, z, a, x', y', z') \\
&\land I_1(x, y, z, a, x', y', z') \rightarrow  I_1(x, y, z, a, x, y', z') \tag{Stability} \\
&\land I_1(x, y, z, a, x', y', z') \rightarrow I_1(x, y, z, a, x', y, z') \\
&\land \ldots \\
&\land I_9(x, y, z, a, x', y', z') \rightarrow  I_9(x, y, z, a, x', y', z) \\
&\land I_9(x, y, z, a, x', y', z') \rightarrow  I_9(x, y, z, a, x', y', z) \\
&\land I_1(x, y, z, a, x', y', z') \rightarrow  \phi[\overrightarrow{x'/x}] \tag{Safety} \\
&\land I_2(x, y, z, a, x', y', z') \rightarrow  \phi[\overrightarrow{x'/x}]  \\
&\land \ldots \\
&\land I_9(x, y, z, a, x', y', z') \rightarrow  \phi[\overrightarrow{x'/x}]\\
\end{align*}
\end{minipage}
\caption{A complete encoding of the verification condition of the example program in~\cref{fig:message-passing}. 
% Variables in $\mathbb{V}$ and $\mathbb{V}_p$ are universally quantified implicitly. 
$I_1$ to $I_9$ are unknown predicates for invariants.}
\label{fig:message-passing-encoding}
\end{figure*}

However, the standarad VC generation method used in the example above is not optimal for our persistency checking setting, which overlooks the fact that, per the transition rules defined in~\cref{fig:small-step-semantics}, only non-deterministic writebacks and explicit persist instructions could alter the non-volatile memory state (i.e. the value of auxiliary variables in $\location'$). 
This entails that stability and safety constraints only needs to be checked at the beginning of each thread, and after memory stores or \textbf{persist} instructions. 

For instance, the stability constraints in~\cref{fig:message-passing-encoding} are equivalent to:

\begin{align*}
& I_1(x, y, z, a, x', y', z') \rightarrow  I_1(x, y, z, a, x, y', z') \land \ldots \land I_1(x, y, z, a, x', y', z') \rightarrow  I_1(x, y, z, a, x', y', z)\\
\land~& I_2(x, y, z, a, x', y', z') \rightarrow  I_2(x, y, z, a, x, y', z') \land \ldots \land I_2(x, y, z, a, x', y', z') \rightarrow  I_2(x, y, z, a, x', y', z)\\
\land~& I_3(x, y, z, a, x', y', z') \rightarrow  I_3(x, y, z, a, x, y', z') \land \ldots \land I_3(x, y, z, a, x', y', z') \rightarrow  I_3(x, y, z, a, x', y', z)\\
\land~& I_4(x, y, z, a, x', y', z') \rightarrow  I_4(x, y, z, a, x, y', z') \land \ldots \land I_4(x, y, z, a, x', y', z') \rightarrow  I_4(x, y, z, a, x', y', z)\\
\land~& I_5(x, y, z, a, x', y', z') \rightarrow  I_5(x, y, z, a, x, y', z') \land \ldots \land I_5(x, y, z, a, x', y', z') \rightarrow  I_5(x, y, z, a, x', y', z)\\
\land~& I_9(x, y, z, a, x', y', z') \rightarrow  I_9(x, y, z, a, x, y', z') \land \ldots \land I_9(x, y, z, a, x', y', z') \rightarrow  I_9(x, y, z, a, x', y', z)
\end{align*}

Note that only stability of $I_1, I_2, I_3, I_4, I_5$ and $I_9$ are checked instead of all invariants. 
This is sound because the stability of an invariant must hold if its predecessor is stable and the invariant does not immediately follow a memory store or \textbf{persist} instruction.
We could then show the soundness by an induction over the program control-flow.
The same optimization can be applied to the safety constraints as well. 

In our implementation that employs a static single assignment representation, the validity checking fragment in~\cref{fig:message-passing-encoding} could also be reduced accordingly. 
For instance, validity constraint is only added between memory store or persist instructions.
Such constraints are also discarded after the last memory store or persist instruction in each thread, since the post-condition is irrelevant to persistency.

Overall, the size of the encoding could be optimized to in worst case quadratic w.r.t. the number of memory stores and persist instructions in the program.  

\subsection{Counterexample-Guided Synthesis}

While invariant generation is a well-studied topic,
traditionally it requires reduction to first-order problem by introducing some template for the unknown invariants.
The constraints can then be solved by an SMT solver, with quantifiers eliminated by utilizing Farkas' Lemma.
However, this approach only works for linear programs, and results in formulas with quadratic number of variables and much larger constraints compared to our encoding, which present challenges for the solver.

\begin{figure}[h]
    \includegraphics[width=0.7\linewidth]{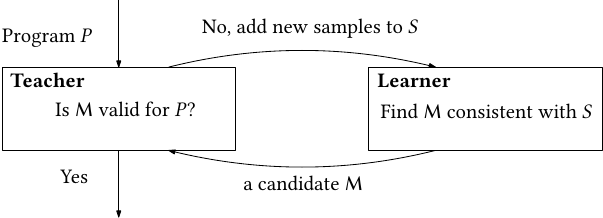}
    \caption{The counterexample-guided synthesis framework of for synthesizing a valid model for unknown predicates.}
    \label{fig:learning-framework}
\end{figure}

Instead, we utilize an approach based on the counterexample-guided inductive synthesis (CEGIS) framework, which is shown in~\cref{fig:learning-framework}, with a data-driven black-box learner, in which invariant are iteratively learned from samples generated from counterexamples.
The samples are basically program states, as formalized below:

\begin{definition}[sample]
A \emph{sample} $d$ is a pair $(I, \overrightarrow{x})$ where $I$ is an invariant placeholder, and $\overrightarrow{x} \in \mathbb{Z}^{|\location| + |\register| + |\location'|}$ a vector of concrete values for shared variables, local variables, and corresponding auxiliary variables.
\end{definition}

Depending on the constraints imposed on a sample, it can be labeled \emph{positive} or \emph{negative}. 
A sample is positive if $I(\overrightarrow{x})$ must hold, and negative if $I(\overrightarrow{x})$ must not hold.
Multiple samples (no matter labeled or not) could form \emph{implicative} sample, written $d_1, d_2, \ldots, d_n \rightarrow d$, meaning that if $d_1, d_2 \ldots d_n$ all holds, then $d$ must hold as well.

The algorithm maintains a \emph{candidate} model $\mathsf{M}$, which initially assigns \texttt{true} to all invariants (Line~\ref{line:model-initialization}),
and a \emph{sample set} $\mathsf{S} = (S^+, S^-, S^{\rightarrow})$, which stores positive, negative and implicative samples respectively.
Our algorithm follows the iterative learning framework in~\cref{fig:learning-framework}, where a teacher module validate the candidate model, and a learner learns a new candidate model from the sample set.

At each iteration, we first check whether $\mathsf{M}$ is a valid model for $\psi$ (Line~\ref{line:while}).
If so, we have proven the correctness of $P$.
Otherwise, the routine $\mathtt{CEGen}(\mathsf{M}, \psi)$ locates the constrained Horn clause in $\psi$ that is not satisfied by $\mathsf{M}$, from which we could then generate a sample as counterexample.

The type of sample obtained depends on the form of the clause.
A clause with no unknown predicates in the body (i.e. antecedent) induces a positive sample, 
while a clause with no unknown predicates in the head (i.e. consequent) induces a negative sample.
If neither condition is met, an implicative example is obtained.

\begin{example}
    We consider the clauses from~\cref{fig:message-passing-encoding}. 
    Initially, $\mathsf{M}$ assigns \texttt{true} to $I_1$ to $I_9$.
    This model satisfies all clauses except the safety constraints.
    For instance, from the clause 
    $I_9(x, y, z, a, x', y', z') \rightarrow  \phi[\overrightarrow{x'/x}]$, which is instantiated into $\top \rightarrow (z' = 1 \rightarrow x' = 1)$, we can obtain a negative sample $(I_9, 0, 0, 0, 0, 0, 0, 1)$, which corresponds to the state where $z' = 1$ and $x' = 0$.

    In the next iteration, the learner obtains the new sample, and returns the candidate \textsf{M} that assigns $z' = 1 \rightarrow x' = 1$ to $I_9$, while assigning \texttt{true} to the other invariants. 
    This model violate the validity clause  $I_8(x, y, z, a, x', y', z') \land z'' = 1 \rightarrow  I_9(x, y, z'', a, x', y', z')$, which is instantiated into $\top \land z'' = 1 \rightarrow (z' = 1 \rightarrow x' = 1)$.
    From this clause we obtain an implicative sample $(I_8, 0,0,0,0,0,0,0) \rightarrow (I_9, 0,0,1,0,0,0,0)$.
    \label{example:ce}
\end{example}

\subsection{Generalization}

Before adding a positive or negative sample into the sample set $\mathsf{S}$, it is first generalized (Line~\ref{line:generalization}).
Generalization is not a necessary step for soundness, yet it improves the learning performance.
To see why, consider the generated sample $(I_9, 0, 0, 0, 0, 0, 0, 1, 0)$ from~\cref{example:ce}.
The variables $x, y, z, a$ and $y'$ are actually irrelevant, since intuitively $I_9$ should not hold on any vector $\overrightarrow{v}$ with $x' = 0$ and $z' = 1$.
The sample could then be generalized into $(I_9, x' = 0 \land z' = 1)$.
In general, it is not always possible to fully eliminate a variable like $x, y, z, a$ and $y'$ in this example, but we could generalize a value (e.g. $x = 0$) into an interval (e.g. $1 \le x \le 3$).

In our algorithm, generalization is carried out by a set of distances $D = \{d_1, d_2, \ldots, d_n\}$ with $0 \in D$.
For each violated clause $\psi$, we obtain the following formula:

\[
\psi' \triangleq \psi \land \bigwedge_{x \in \location \cup \location', d \in D} \{x \ge \mathsf{M}[x] - d, x \le \mathsf{M}[x] + d\} 
\]

Since $0 \in D$, $\psi'$ is unsatisfiable.
By making all the constraints $x \ge \mathsf{M}[x] - d$ and  $x \le \mathsf{M}[x] + d$ \emph{soft constraints}, we could obtain an \emph{unsat core} from an SMT solver.
Each of the unsat core constraint represents an interval $[\mathsf{M}[x]-d, +\infty)$ or $(-\infty,\mathsf{M}[x]+d]$.
Their conjunction then forms the generalized interval sample $(I, \xi)$, where $\xi$ is a interval constraint over $\location \cup \register \cup \location'$.

\begin{example}
Suppose $D = \{0\}$, for the negative sample in~\cref{example:ce}, we obtain the following formula

\begin{align*}
z' = 1 &\rightarrow x' = 1 \land 
z' \le 1 \land z' \ge 1 \land \\
&\bigwedge_{v \in \{x, y, z, a, x', y'a'\}} v \le 0 \land v \ge 0
\end{align*}

After calling an SMT solver on this formula, it returns the unsat core $\{z' \le 1, z' \ge 1, x' \le 0, x' \ge 0\}$, which corresponds to $z' = 1 \land x' = 0$.
We then add the generalized sample $(I_9, x' = 0 \land z' = 1)$ to the sample set, instead of the original $(I_9, 0,0,0,0,0,0,1)$.
\end{example}

\section{Black-box Learning}
\label{sec:learning}

In this section, we briefly discuss the learner as in~\cref{fig:learning-framework}.
Given a sample set $\mathsf{S} = (S^+, S^-, S^\rightarrow)$, it is supposed to return a candidate model \textsf{M} that is consistent with \textsf{S}. 
We modify and extend the classical C5.0 decision tree learning algorithm implemented in the Horn-ICE~\cite{ezudheenHornICELearningSynthesizing2018} framework to support interval samples.
The learning algorithm is demonstrated in Algorithm~\ref{alg:learner}. 

Assume a fixed set of attributes $A = \{a_1, a_2, \ldots, a_n\}$, an \emph{atomic predicate} $\delta$ is either $a \le t$, where $a \in A$ and $t \in \mathbb{Z}$,
or $I = I_i$ for each unknown predicate $I_i$.
The goal is to learn a decision tree which is a Boolean combination of atomic predicates. 
A candidate model can also be represented in this form.

\begin{algorithm}[t]
    \SetKwInOut{Input}{input}
    \SetKwInOut{Output}{output}
    % \SetKwFunction{FBLearner}{BoundedLearner}
    \SetKwFunction{Learner}{Learner}
    \SetKwProg{myproc}{Procedure}{}{}
    \Input{A sample set $\mathsf{S} = (S^+, S^-, S^\rightarrow)$}
    \Output{A candidate model $\mathsf{M}$ in the form of decision tree}
    \BlankLine
    \myproc{\Learner{$\mathsf{S}$}} {

    \If{$S^- = \emptyset$ or $S^+ =\emptyset$ } { \label{line:learning-check-condition}
        result $\leftarrow$ \texttt{Label}($S^\rightarrow$) \label{line:label}

        \If{result} {
            \Return{a single node tree labeled with \texttt{true} or \texttt{false}, respectively}
        }
    }

    \If{$|S| = 1$} { \label{line:element}
        \Return \texttt{Nil};
    }

    $\mathsf{\delta} \leftarrow \mathtt{SelectPredicate()}$;

    $S_{\delta}, S_{\neg \delta} \leftarrow \mathtt{Split(S)}$; \label{line:split}

    $T_0 \leftarrow$ \Learner{$S_{\delta}$}

    $T_1 \leftarrow$ \Learner{$S_{\neg \delta}$}

    \If{$T_0 = \mathtt{Nil}$ or $T_1 = \mathtt{Nil}$} {
        \Return \texttt{Nil};
    }

    \Return{a tree with root node labeled with $a \le t$, with left subtree $T_0$ and right subtree $T_1$}
    }

    \caption{Decision tree learner}
    \label{alg:learner}
\end{algorithm}

It first checks whether the positive (resp. negative) sample set is empty (Line~\ref{line:learning-check-condition}), and if so, attempts to assign all samples (including samples in $S^\rightarrow$ that are neither positive nor negative) negative (resp. positive).
Since this might violate constraints imposed by the implicative samples, the routine \texttt{Label} (Line~\ref{line:label}) first checks whether this operation would result in inconsistency, which is the classical HORNSAT problem~\cite{dowlingLineartimeAlgorithmsTesting1984} that can be solved in linear time. 

If the check succeeds, it propagates the assignment to other samples that are forced to be positive or negative according to $S^\rightarrow$.
Otherwise, the label of current decision tree node can not yet be decided, and we need to split the sample set for finer granularity.

\paragraph{Predicate Selection}

We firstly ensure that the sample set can be split (i.e. has at least two elements, Line~\ref{line:element}).
If not, this signifies that the input sample set is itself inconsistent, and no valid model exists.
To split the samples, the atomic predicate which induces the most information gain is selected.

\begin{align*}
\mathtt{Gain}(S, S_{\delta}, S_{\neg \delta}) =~&\mathtt{Entropy}(S) - \\
&\mathtt{Entropy}(S_{\delta}) - \mathtt{Entropy}(S_{\neg \delta})
\end{align*}

However, the existing mechanism for computing Shannon entropy does not apply to generalized interval samples.
We propose the following method instead.
For an interval sample $d = (I, \xi)$, we compute its \emph{weight} as

\[
\mathtt{weight(d)} = \sqrt{\prod_{a \in A} |\xi(a)|}
\]

Specifically, we define the weight of a non-interval sample as 1.
The entropy of a sample set $S$ is then 

\[
\mathtt{Entropy}(S) = - \frac{w^+}{w^+ + w^-}\mathit{log}_2\frac{w^+}{w^+ + w^-} - \frac{w^-}{w^+ + w^-}\mathit{log}_2\frac{w^+}{w^+ + w^-}
\]
where $w^+$ and $w^-$ are the sum of weights of the samples in $S^+$ and $S^-$, respectively.

After an atomic predicate $\delta$ is selected, the sample set is separated according to whether $\delta$ holds or not (Line~\ref{line:split}).
We then recursively build a decision tree on each set and combine them into the desired candidate model.

\section{Evaluation}

\label{sec:evaluation}

We have implemented the proposed algorithm in a prototype tool called \toolname{} (\textit{Persistent INVariant with ICE}).
It is based on the Boogie program verifier~\cite{barnettBoogieModularReusable2006}, whose verification condition generator we leverage and modify. 
At the backend, the learner module is based on the original Horn-ICE learner~\cite{ezudheenHornICELearningSynthesizing2018}, which is itself an adaptation of the classical C5.0 algorithm~\cite{quinlanC45ProgramsMachine1993}, while the teacher module is built with Z3.
We implement the generalization method in~\cref{sec:algorithm} with a fixed set of distances $D = \{0, 1, \ldots, 10, 20\}$.

The attributes used in decision tree learning is configurable.
In our experiments, we include attributes in the octagonal domain, i.e. $\pm x \pm y$ for each pair of variables $x, y$. Besides, we also add the simple attribute $x$ for each variable $x \in \location$.

\subsection{Case Study}

We first show the effectiveness of \toolname{}, and the limitations of existing methods, on a tricky example with locks, which is collected from~\cite{raadPersistentOwickiGriesReasoning2020}. 

The program is given in~\cref{fig:case-study}, where we want to show $z = 1 \rightarrow x = 1 \land y = 1$ holds for all non-volatile memory states.
Intuitively, the mutex $m$ ensures that execution of the two threads does not interleave.
Therefore, if we observe $z = 1$ after system failure, the first thread must have terminated successfully.
This entails that $x = 1 \land y = 1$ must hold.

Though the informal declarative proof above seems trivial, 
we have tested $\pmverify{}$, which is based on declarative methods, and it fails to either prove or refute this problem,
since the lock primitive is basically an unbounded spin loop where a \textbf{CAS} instruction is trying to claim the mutex variable.
This shows that while this methodology is intuitive for manual proof, it is not well suited for automated verification, especially when the program includes unbounded loops.

\begin{figure}[ht]
\center
\begin{BVerbatim}[baseline=c, commandchars=\\\{\}]
lock(m, 1);
x = 1;
y = 1;
persist x;
persist y;
unlock(m);
\end{BVerbatim}
\quad$\parallel$\quad
\begin{BVerbatim}[baseline=c]
lock(m, 2);
c = x;
if (c = 1):
    z = 1;
    persist z;
unlock(m);
\end{BVerbatim}
\caption{A message passing program protected by mutex.}
\label{fig:case-study}
\end{figure}

On the other hand, finding invariants as proof argument is not as straightforward. 
In fact, it takes $\toolname{}$ 113 iterations and 115 seconds to find all the valid invariants and solve this problem.
During the algorithm, a total of 1 positive sample, 4 negative samples and 108 implicative samples are generated.

The crux here is to establish a stronger invariant than the desired safety property. 
In particular, it should entail $m = 2 \rightarrow x'  = 1 \land y' = 1$, which signifies that $x$ and $y$ must have both persisted when the second thread enters the critical region.
For instance, $\toolname{}$ derives the invariant $x' = 1 \rightarrow x = 1 \land y' = 1 \rightarrow y = 1 \land m \neq 1 \rightarrow (x' = 1 \land y' = 1) \land z' = 1 \rightarrow z = 1 \land z = 1 \rightarrow (x' = 1 \land y' = 1) \land z' = 1 \rightarrow (x' = 1 \land y' = 1)$ at the start of each threads.
This property also holds at all program locations, therefore proving the goal $z = 1 \rightarrow x = 1 \land y = 1$.

\subsection{Experimental Results}

In this section, we detail a more thorough experiment to compare with existing methods for proving correctness of PMEM programs.

\paragraph{Baseline}

As far as we know, the only safety checker for non-volatile memories is developed by Marmanis et al.~\cite{marmanisSMTBasedVerificationPersistency2023}. 
It is based on the declarative model of Intel-x86~\cite{raadPersistencySemanticsIntelx862020}, requires manual annotation of the invariants, and validates the persistent invariants by proving irreflexivity of event order.
Unfortunately, it is not publicly available and we are unable to obtain this tool and its benchmarks.

On the other hand, Han et al. recently developed the tool \pmverify{}~\cite{hanRobustnessVerificationChecking2025}, which adopts a similiar method but is for proving robustness of programs running on PMEM.
Robustness is a strong property, and is a sufficent but not necessary correctness criterion if the checked program is safe in terms of memory consistency.
However, the results generated from \pmverify{} might contain false positives.
To use it as a safety checker, we use \deagle{}~\cite{fanSatisfiabilityModuloOrdering2023}, the state-of-the-art concurrent program verifier, to pair with it and check memory consistency.
We first let \pmverify{} prove robustness of the input program, and if the result is positive, we leverage \deagle{} to validate its correctness. 
We denote this setup of combining these two tools as $\pmverify{}^+$ below.

\paragraph{Benchmarks}

To evaluate the effectiveness of the tools in terms of safety verification, we collected a set of 20 programs from the literature~\cite{raadPersistentOwickiGriesReasoning2020, raadPersistencySemanticsIntelx862020, khyzhaTamingX86TSOPersistency2021, abdullaDecidingReachabilityPersistent2021}. 
This benchmark includes a set of litmus tests for PMEM, which are programs that are tricky to solve, e.g. with locks or non-linear arithmetics.
Some of the programs have been specified.
We manually inspect other programs and specify a relevant safety property based on expected output.
\begin{figure}[t]
    \centering
    \begin{tikzpicture}
    \pgfplotsset{width=0.6\linewidth}
    \begin{loglogaxis}[%
    xlabel = $\pmverify{}^+$ ,
    ylabel = \toolname{} ,
    enlargelimits=false,
    ]
    \addplot[only marks, mark=x] table [%
    x = PMVerify, 
    y = PInv, 
    ]{pmverify-pinv.dat};
    \addplot [dashed, samples at={0.1,80}] {x};
    \end{loglogaxis}
    \end{tikzpicture}
    \caption{Running time (s) of \toolname~ compared with $\pmverify{}^+$. Cases that timeout count as 120s.}
    \label{fig:scatterplot}
\end{figure}
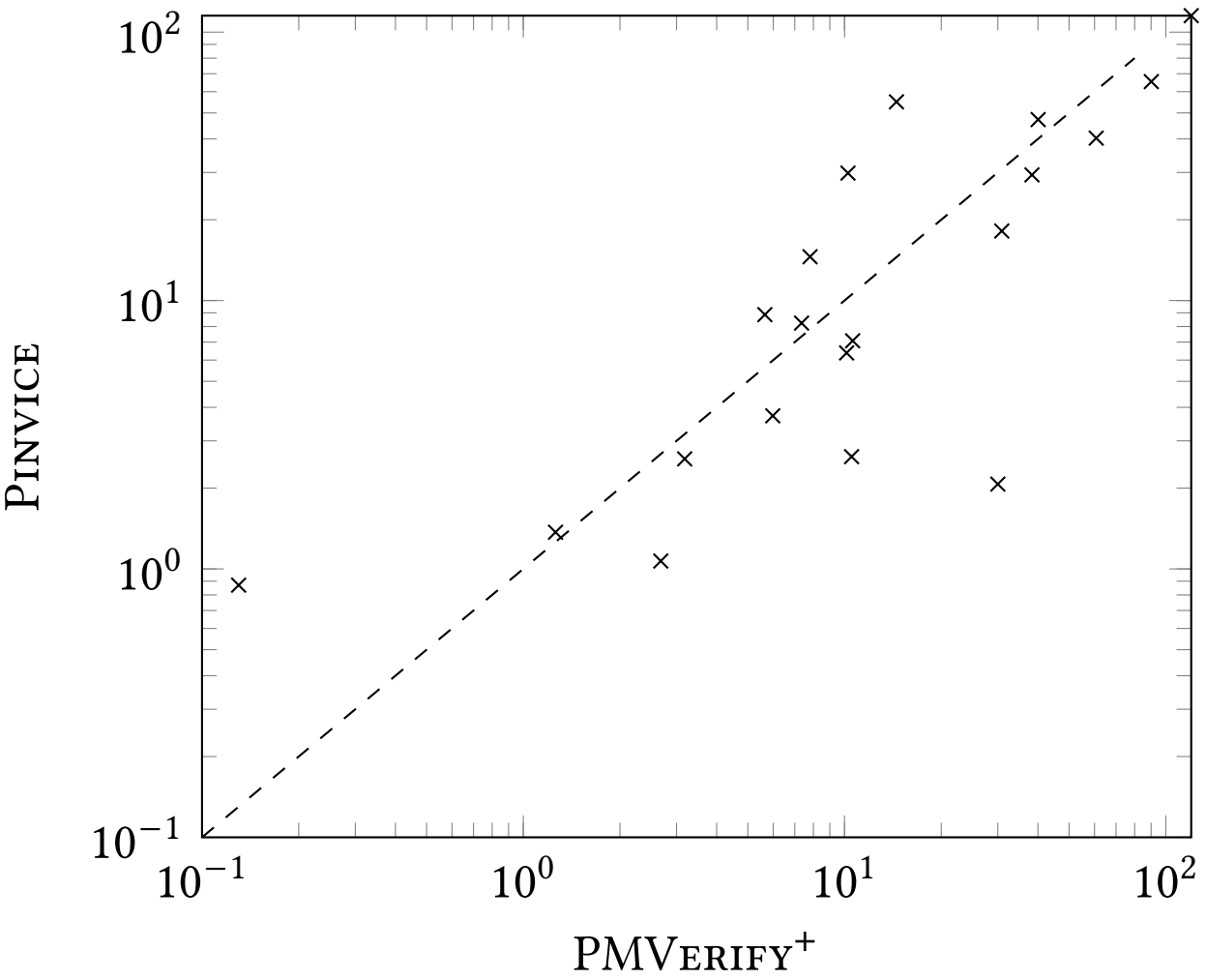

\paragraph{Results}

\cref{table:main} shows the experimental results. 
It demonstrates the number of correctly and incorrectly verified cases.
For our tool, we also report the number of iterations needed to learn a valid model.
It shows the efficacy of our algorithm as it outperforms $\pmverify{}^+$ while solving one more case. 
Unsurprisingly, since $\pmverify{}$ has to prove robustness first, it classifies most cases in the benchmark that are non-robust to be problematic.
It also produces false negatives (e.g. on~\cref{fig:case-study}) since it underapproximates the program by bounded model checking.  
Unlike $\pmverify{}^+$, $\toolname{}$ does not induce false positives and ensures that all reported vulnerabilies are genuine.

In terms of performance, $\toolname{}$ is slightly more efficient with a 1.1x speedup. 
The scatter-plot in~\cref{fig:scatterplot} compares the time in more detail.
For most cases, a correct model can be synthesized within 20 iterations.

\begin{table}[t]
    \centering

    \caption{Evaluation of \toolname{}~and $\pmverify{}^+$ on the collected benchmarks (20 programs in total). Correct/Incorrect/Unknown contain the total number of cases each tool solves correctly, incorrectly, or fails to give an answer. }
    \label{table:main}
    \begin{tabular}{llll}
    \toprule
                                 & \toolname{} & $\pmverify{}^+$  \\
    \midrule
    Correct                           & 20       & 3 \\
    Incorrect                          & 0      & 16 \\
    Unknown                      & 0       & 1 \\
    Average Time                 & 22.99s    & 25.01s \\
    Standard Deviation           & 29.39s    & 32.02s \\
    Average Iteration           & 57.95    & -  \\
    \bottomrule
    \end{tabular}
\end{table}

We also evaluate $\toolname{}$ on this benchmark with the generalization optimization in~\cref{sec:algorithm} disabled, referred to as $\toolname{}^-$.
$\toolname{}^-$ timeouts on two tricky cases, and it takes 36.45 seconds on average to finish verification.
In other words, the generalization optimization achieves a 1.6x speedup. 
\cref{table:details} shows the details of the performance of each tool on the benchmark.
This shows that our optimization method has improved the performance.

\begin{table*}
\centering
\caption{Details of experimental results. For \toolname{}, we also show the number of samples and iterations needed to learn a valid model.}
\label{table:details}
\begin{tabular}{lrrrrrrrr}
    \toprule
   & \multicolumn{4}{c}{\toolname{}}                                                                                                       & \multicolumn{1}{c}{}     & \multicolumn{2}{c}{$\pmverify{}^+$}                          & \multicolumn{1}{c}{$\toolname{}^-$}  \\
   & \multicolumn{1}{c}{Positive} & \multicolumn{1}{c}{Negative} & \multicolumn{1}{c}{Implicative} & \multicolumn{1}{c}{Iterations} & \multicolumn{1}{c}{Time} & \multicolumn{1}{c}{Result} & \multicolumn{1}{c}{Time} & \multicolumn{1}{c}{Time}   \\
   \midrule
1  & 5                            & 1                            & 3                               & 9                              & 2.07                     & incorrect                  & 30.01                    & 2.2                        \\
2  & 9                            & 1                            & 56                              & 66                             & 54.99                    & incorrect                  & 14.51                    & 98.29                      \\
3  & 8                            & 1                            & 16                              & 25                             & 18.16                    & incorrect                  & 30.87                    & 28.01                      \\
4  & 4                            & 1                            & 2                               & 7                              & 1.07                     & incorrect                  & 2.68                     & 1.98                       \\
5  & 6                            & 1                            & 4                               & 11                             & 2.57                     & incorrect                  & 3.18                     & 3.3                        \\
6  & 6                            & 1                            & 10                              & 17                             & 7.08                     & incorrect                  & 10.6                     & 10.2                       \\
7  & 4                            & 1                            & 108                             & 113                            & 115.19                   & unknown                    & timeout                      & timeout                    \\
8  & 8                            & 1                            & 26                              & 35                             & 14.56                    & incorrect                  & 7.81                     & 20.21                      \\
9  & 9                            & 1                            & 86                              & 96                             & 65.43                    & incorrect                  & 90.15                    & 104.74                     \\
10 & 8                            & 1                            & 50                              & 59                             & 40.28                    & incorrect                  & 60.73                    & 90.56                      \\
11 & 3                            & 1                            & 2                               & 6                              & 0.87                     & incorrect                  & 0.13                     & 0.63                       \\
12 & 5                            & 1                            & 10                              & 16                             & 8.24                     & incorrect                  & 7.35                     & 10.29                      \\
13 & 4                            & 1                            & 6                               & 11                             & 2.62                     & correct                    & 10.52                    & 1.29                       \\
14 & 4                            & 119                          & 44                              & 167                            & 6.38                     & correct                    & 10.15                    & 10.51                      \\
15 & 5                            & 1                            & 3                               & 9                              & 1.37                     & incorrect                  & 1.26                     & 1.74                       \\
16 & 6                            & 1                            & 10                              & 17                             & 3.72                     & correct                    & 5.98                     & 4.82                       \\
17 & 6                            & 1                            & 14                              & 21                             & 8.86                     & incorrect                  & 5.65                     & 10.98                      \\
18 & 8                            & 1                            & 47                              & 56                             & 29.84                    & incorrect                  & 10.25                    & 38.49                      \\
19 & 8                            & 1                            & 47                              & 56                             & 29.39                    & incorrect                  & 38.33                    & 50.83                      \\
20 & 8                            & 178                          & 176                             & 362                            & 47.23                    & incorrect                  & 40.06                    & timeout         \\          
\bottomrule
\end{tabular}
\end{table*}

\section{Related Works}
\label{sec:related}

\paragraph{Persistent Models} 
Early researches on persistent memory focus on certain declarative persistency models, 
which Pelly et al.~\cite{pelleyMemoryPersistency2014} classified into three categories: \textit{strict persistency, epoch persistency} and \textit{strand persistency}.
Strict persistency is the strongest model such that the recovered state is always an observable volatile state~\cite{ekemarkTSOPEREfficientCoherenceBased2021, jeongPMEMspecPersistentMemory2021}.
% It simplifies reasoning about persistency with a high performance cost.
Epoch persistency introduces persist barriers that separate an execution into epochs, and operations in different epochs are ordered with each other. 
Epoch persistency under SC is described in \cite{pelleyMemoryPersistency2014}. 
The first formal definition of epoch persistency is given by~\cite{izraelevitzLinearizabilityPersistentMemory2016} under release consistency, and \cite{raadPersistenceSemanticsWeak2018} formally describes operational and declarative semantics of epoch persistency under \texttt{x86-TSO}. 
Similarly, Strand persistency also separates execution into strands, but operations are ordered within a strand, and operations on different strands execute concurrently. 
StrandWeaver~\cite{gogteRelaxedPersistOrdering2020} implements strand persistency in hardware to minimally constrain persists to PMEMs. 

Recently, the persistency model of mainstream hardware architecture have been formalized. 
\cite{raadWeakPersistencySemantics2019} develops PARMv8 model for ARMv8, as well as Px86~\cite{raadPersistencySemanticsIntelx862020} for Intel-x86. 
The PEx86 model~\cite{raadExtendingIntelx86Consistency2022} is later proposed which includes non-temporal stores. 
Alternative models such as \texttt{DPTSO}~\cite{khyzhaTamingX86TSOPersistency2021} and view-based models for Intel-x86 and Armv8~\cite{choRevampingHardwarePersistency2021} are proposed to further develop these formalisms.

\paragraph{Black-Box Methods in Verification} 

Black-box technique has been widely used in safety verification, particularly for invariant synthesis.
The pioneer of this field is Daikon~\cite{ernstQuicklyDetectingRelevant2000} which infers conjunctive invariants from dynamic tests. 
The Houdini~\cite{flanaganHoudiniAnnotationAssistant2001} algorithm enhance it and ensures the inductiveness of the synthesized invariant. 
Learning was introduced to verification explicitly in~\cite{cobleighLearningAssumptionsCompositional2003}. 
Angluin's $L^{*}$ algorithm for exact learning~\cite{angluinLearningRegularSets1987} is later applied to areas such as synthesis of assume-guarantee contracts~\cite{heSymbolicAssumeguaranteeReasoning2014, heLearningBasedAssumeGuaranteeRegression2016}.

A line of work uses data-driven approaches supported by machine learning instead. 
This includes decision tree~\cite{gargLearningInvariantsUsing2016,krishnaLearningInvariantsUsing2015,xuIntervalCounterexamplesLoop2020}, support vector machine~\cite{liAutomaticLoopinvariantGeneration2017,sharmaInterpolantsClassifiers2012} and neuron networks~\cite{siLearningLoopInvariants2018,yaoLearningNonlinearLoop2020}, etc. 
The ICE framework for invariant generation~\cite{gargICERobustFramework2014} introduces implicative examples to invariant learning, which are further extended to Horn implicative samples~\cite{ezudheenHornICELearningSynthesizing2018}.
Black-box approaches are also applied to liveness properties recently, including termination analysis~\cite{xuDataDrivenLoopBound2022} and non-termination analysis~\cite{hanDatadrivenRecurrentSet2023}.

\paragraph{Persistency Bug Detection}
Several tools have been developed to assist persistent programming, including testing applications such as XFDetector~\cite{liuCrossFailureBugDetection2020}, PMTest~\cite{liuPMTestFastFlexible2019} and PMDebugger~\cite{diFastFlexibleComprehensive2021}. Yat~\cite{lantzYatValidationFramework2014} is a model checker that exhaustively explores all persistence orders and crash points. The model checker Jaaru~\cite{gorjiaraJaaruEfficientlyModel2021} reduces search space by focusing on the last writes to each location. 
~\cite{huangDiscoveringLikelyProgram2024} automatically discovers likely invariants for non-volatile memories, but as the name suggests, the generated invariants might be spurious. 
On the other hand, a few program verifiers also exist for non-volatile memories.
% To our knowledge, the only safety verification tool for persistent memories is introduced in~\cite{marmanisSMTBasedVerificationPersistency2023}, 
This includes the robustness checker $\pmverify{}$~\cite{hanRobustnessVerificationChecking2025} and the persistent invariant checker in~\cite{marmanisSMTBasedVerificationPersistency2023}
, which utilizes an SMT-based method to formally verify persistent invariants. 
The essential idea of both tools is to explore the possible executions caused by thread interleaving and search for inconsistency in terms of partial orders. 
This framework is proposed in~
\cite{alglavePartialOrdersEfficient2013} to model possible executions of multi-threaded programs. 
A line of works expand on this idea, such as lazy sequentialization~\cite{inversoBoundedModelChecking2014}, and ordering consistency theory~\cite{heSatisfiabilityModuloOrdering2021,fanSatisfiabilityModuloOrdering2023}.
However, they rely on bounded model checking to handle unbounded loops.

\section{Conclusion}

In this paper, we propose an algorithm framework for safety verification of programs running on non-volatile memory.
The basis of our approach is an operational model that allows reasoning about non-volatile memory state in a rely-guarantee style (\cref{sec:proof-sys}).
With an optimal verification condition encoding, automated synthesis of proof arguments (i.e. the invariants) is achieved by counterexample-guided synthesis approach with a black-box decision tree learner.
Our implementation is evaluated on a variety of programs collected from the literature, which shows its effectiveness of verifying safety properties of persistent memory, and its advantage over existing works based on declarative methods. 

\label{sec:conclusion}

\paragraph{Limitations}

The black-box approach is utilized in this paper to handle non-linear constraints. 
However, since it is based on decision tree learning, currently it only supports quantifier-free models.
This prevents us from verifying certain programs, such as those with arrays, since such programs typically require quantified invariants. 

\paragraph{Future Works}

While recent research on non-volatile memory focuses on safety verification and bug detection, 
verification of liveness properties remain unexplored.
Since termination analysis typically requires supporting invariants, our algorithm in this paper could serve as basis for future research. Another possible direction is to extend the proof system to weak memory models, as we assume sequential consistency in this paper. 
The research by Lahav et al.~\cite{lahavOwickiGriesReasoningWeak2015} extends the classical Owicki-Gries reasoning to weak memory models and could serve as the basis to generalize our approach to real-world architectures.

% \newpage

% \begin{acks}
% \end{acks}

\bibliographystyle{ACM-Reference-Format}
\bibliography{PInv}

@article{abdullaDecidingReachabilityPersistent2021,
  title = {Deciding Reachability under Persistent X86-{{TSO}}},
  author = {Abdulla, Parosh Aziz and Atig, Mohamed Faouzi and Bouajjani, Ahmed and Kumar, K. Narayan and Saivasan, Prakash},
  year = 2021,
  month = jan,
  journal = {Proceedings of the ACM on Programming Languages},
  volume = {5},
  number = {POPL},
  pages = {1--32},
  issn = {2475-1421},
  doi = {10.1145/3434337}
}

@inproceedings{alglavePartialOrdersEfficient2013,
  title = {Partial {{Orders}} for {{Efficient Bounded Model Checking}} of~{{Concurrent~Software}}},
  booktitle = {Computer {{Aided Verification}}},
  author = {Alglave, Jade and Kroening, Daniel and Tautschnig, Michael},
  editor = {Sharygina, Natasha and Veith, Helmut},
  year = 2013,
  series = {Lecture {{Notes}} in {{Computer Science}}},
  pages = {141--157},
  publisher = {Springer},
  address = {Berlin, Heidelberg},
  doi = {10.1007/978-3-642-39799-8_9},
  isbn = {978-3-642-39799-8}
}

@article{angluinLearningRegularSets1987,
  title = {Learning Regular Sets from Queries and Counterexamples},
  author = {Angluin, Dana},
  year = 1987,
  month = nov,
  journal = {Information and Computation},
  volume = {75},
  number = {2},
  pages = {87--106},
  issn = {0890-5401},
  doi = {10.1016/0890-5401(87)90052-6}
}

@inproceedings{arulrajHowBuildNonVolatile2017,
  title = {How to {{Build}} a {{Non-Volatile Memory Database Management System}}},
  booktitle = {Proceedings of the 2017 {{ACM International Conference}} on {{Management}} of {{Data}}},
  author = {Arulraj, Joy and Pavlo, Andrew},
  year = 2017,
  month = may,
  series = {{{SIGMOD}} '17},
  pages = {1753--1758},
  publisher = {Association for Computing Machinery},
  address = {New York, NY, USA},
  doi = {10.1145/3035918.3054780},
  isbn = {978-1-4503-4197-4}
}

@inproceedings{barnettBoogieModularReusable2006,
  title = {Boogie: {{A Modular Reusable Verifier}} for {{Object-Oriented Programs}}},
  shorttitle = {Boogie},
  booktitle = {Formal {{Methods}} for {{Components}} and {{Objects}}},
  author = {Barnett, Mike and Chang, Bor-Yuh Evan and DeLine, Robert and Jacobs, Bart and Leino, K. Rustan M.},
  editor = {{de Boer}, Frank S. and Bonsangue, Marcello M. and Graf, Susanne and {de Roever}, Willem-Paul},
  year = 2006,
  series = {Lecture {{Notes}} in {{Computer Science}}},
  pages = {364--387},
  publisher = {Springer},
  address = {Berlin, Heidelberg},
  doi = {10.1007/11804192_17},
  isbn = {978-3-540-36750-5}
}

@inproceedings{bilaViewBasedOwickiGries2022,
  title = {View-{{Based Owicki}}--{{Gries Reasoning}} for {{Persistent}} X86-{{TSO}}},
  booktitle = {Programming {{Languages}} and {{Systems}}},
  author = {Bila, Eleni Vafeiadi and Dongol, Brijesh and Lahav, Ori and Raad, Azalea and Wickerson, John},
  editor = {Sergey, Ilya},
  year = 2022,
  series = {Lecture {{Notes}} in {{Computer Science}}},
  pages = {234--261},
  publisher = {Springer International Publishing},
  address = {Cham},
  doi = {10.1007/978-3-030-99336-8_9},
  isbn = {978-3-030-99336-8}
}

@article{boehmPersistenceProgrammingModels2016,
  title = {Persistence Programming Models for Non-Volatile Memory},
  author = {Boehm, Hans-J. and Chakrabarti, Dhruva R.},
  year = 2016,
  month = jun,
  journal = {ACM SIGPLAN Notices},
  volume = {51},
  number = {11},
  pages = {55--67},
  issn = {0362-1340},
  doi = {10.1145/3241624.2926704}
}

@article{castroHardwareTransactionalMemory2019,
  title = {Hardware {{Transactional Memory}} Meets Memory Persistency},
  author = {Castro, Daniel and Romano, Paolo and Barreto, Jo{\~a}o},
  year = 2019,
  month = aug,
  journal = {Journal of Parallel and Distributed Computing},
  volume = {130},
  pages = {63--79},
  issn = {0743-7315},
  doi = {10.1016/j.jpdc.2019.03.009}
}

@inproceedings{chenEfficientlyDetectingConcurrency2022,
  title = {Efficiently Detecting Concurrency Bugs in Persistent Memory Programs},
  booktitle = {Proceedings of the 27th {{ACM International Conference}} on {{Architectural Support}} for {{Programming Languages}} and {{Operating Systems}}},
  author = {Chen, Zhangyu and Hua, Yu and Zhang, Yongle and Ding, Luochangqi},
  year = 2022,
  month = feb,
  series = {{{ASPLOS}} '22},
  pages = {873--887},
  publisher = {Association for Computing Machinery},
  address = {New York, NY, USA},
  doi = {10.1145/3503222.3507755},
  isbn = {978-1-4503-9205-1}
}

@article{chenHiNFSPersistentMemory2018,
  title = {{{HiNFS}}: {{A Persistent Memory File System}} with {{Both Buffering}} and {{Direct-Access}}},
  shorttitle = {{{HiNFS}}},
  author = {Chen, Youmin and Shu, Jiwu and Ou, Jiaxin and Lu, Youyou},
  year = 2018,
  month = apr,
  journal = {ACM Transactions on Storage},
  volume = {14},
  number = {1},
  pages = {4:1--4:30},
  issn = {1553-3077},
  doi = {10.1145/3204454}
}

@inproceedings{chenUsingCrashHoare2015,
  title = {Using {{Crash Hoare}} Logic for Certifying the {{FSCQ}} File System},
  booktitle = {Proceedings of the 25th {{Symposium}} on {{Operating Systems Principles}} - {{SOSP}} '15},
  author = {Chen, Haogang and Ziegler, Daniel and Chajed, Tej and Chlipala, Adam and Kaashoek, M. Frans and Zeldovich, Nickolai},
  year = 2015,
  pages = {18--37},
  publisher = {ACM Press},
  address = {Monterey, California},
  doi = {10.1145/2815400.2815402},
  isbn = {978-1-4503-3834-9}
}

@inproceedings{choRevampingHardwarePersistency2021,
  title = {Revamping Hardware Persistency Models: View-Based and Axiomatic Persistency Models for {{Intel-x86}} and {{Armv8}}},
  shorttitle = {Revamping Hardware Persistency Models},
  booktitle = {Proceedings of the 42nd {{ACM SIGPLAN International Conference}} on {{Programming Language Design}} and {{Implementation}}},
  author = {Cho, Kyeongmin and Lee, Sung-Hwan and Raad, Azalea and Kang, Jeehoon},
  year = 2021,
  month = jun,
  series = {{{PLDI}} 2021},
  pages = {16--31},
  publisher = {Association for Computing Machinery},
  address = {New York, NY, USA},
  doi = {10.1145/3453483.3454027},
  isbn = {978-1-4503-8391-2}
}

@inproceedings{cobleighLearningAssumptionsCompositional2003,
  title = {Learning {{Assumptions}} for {{Compositional Verification}}},
  booktitle = {Tools and {{Algorithms}} for the {{Construction}} and {{Analysis}} of {{Systems}}},
  author = {Cobleigh, Jamieson M. and Giannakopoulou, Dimitra and P{\u A}s{\u A}reanu, Corina S.},
  editor = {Garavel, Hubert and Hatcliff, John},
  year = 2003,
  pages = {331--346},
  publisher = {Springer},
  address = {Berlin, Heidelberg},
  doi = {10.1007/3-540-36577-X_24},
  isbn = {978-3-540-36577-8}
}

@inproceedings{diFastFlexibleComprehensive2021,
  title = {Fast, Flexible, and Comprehensive Bug Detection for Persistent Memory Programs},
  booktitle = {Proceedings of the 26th {{ACM International Conference}} on {{Architectural Support}} for {{Programming Languages}} and {{Operating Systems}}},
  author = {Di, Bang and Liu, Jiawen and Chen, Hao and Li, Dong},
  year = 2021,
  month = apr,
  series = {{{ASPLOS}} '21},
  pages = {503--516},
  publisher = {Association for Computing Machinery},
  address = {New York, NY, USA},
  doi = {10.1145/3445814.3446744},
  isbn = {978-1-4503-8317-2}
}

@article{dowlingLineartimeAlgorithmsTesting1984,
  title = {Linear-Time Algorithms for Testing the Satisfiability of Propositional Horn Formulae},
  author = {Dowling, William F. and Gallier, Jean H.},
  year = 1984,
  month = oct,
  journal = {The Journal of Logic Programming},
  volume = {1},
  number = {3},
  pages = {267--284},
  issn = {0743-1066},
  doi = {10.1016/0743-1066(84)90014-1}
}

@inproceedings{ekemarkTSOPEREfficientCoherenceBased2021,
  title = {{{TSOPER}}: {{Efficient Coherence-Based Strict Persistency}}},
  shorttitle = {{{TSOPER}}},
  booktitle = {2021 {{IEEE International Symposium}} on {{High-Performance Computer Architecture}} ({{HPCA}})},
  author = {Ekemark, Per and Yao, Yuan and Ros, Alberto and Sagonas, Konstantinos and Kaxiras, Stefanos},
  year = 2021,
  month = feb,
  pages = {125--138},
  issn = {2378-203X},
  doi = {10.1109/HPCA51647.2021.00021}
}

@inproceedings{ernstQuicklyDetectingRelevant2000,
  title = {Quickly Detecting Relevant Program Invariants},
  booktitle = {Proceedings of the 22nd International Conference on {{Software}} Engineering},
  author = {Ernst, Michael D. and Czeisler, Adam and Griswold, William G. and Notkin, David},
  year = 2000,
  month = jun,
  series = {{{ICSE}} '00},
  pages = {449--458},
  publisher = {Association for Computing Machinery},
  address = {New York, NY, USA},
  doi = {10.1145/337180.337240},
  isbn = {978-1-58113-206-9}
}

@article{ezudheenHornICELearningSynthesizing2018,
  title = {Horn-{{ICE}} Learning for Synthesizing Invariants and Contracts},
  author = {Ezudheen, P. and Neider, Daniel and D'Souza, Deepak and Garg, Pranav and Madhusudan, P.},
  year = 2018,
  month = oct,
  journal = {Proceedings of the ACM on Programming Languages},
  volume = {2},
  number = {OOPSLA},
  pages = {131:1--131:25},
  doi = {10.1145/3276501}
}

@article{fanSatisfiabilityModuloOrdering2023,
  title = {Satisfiability {{Modulo Ordering Consistency Theory}} for {{SC}}, {{TSO}}, and {{PSO Memory Models}}},
  author = {Fan, Hongyu and Sun, Zhihang and He, Fei},
  year = 2023,
  month = mar,
  journal = {ACM Transactions on Programming Languages and Systems},
  volume = {45},
  number = {1},
  pages = {6:1--6:37},
  issn = {0164-0925},
  doi = {10.1145/3579835}
}

@inproceedings{flanaganHoudiniAnnotationAssistant2001,
  title = {Houdini, an {{Annotation Assistant}} for {{ESC}}/{{Java}}},
  booktitle = {{{FME}} 2001: {{Formal Methods}} for {{Increasing Software Productivity}}},
  author = {Flanagan, Cormac and Leino, K. Rustan M.},
  editor = {Oliveira, Jos{\'e} Nuno and Zave, Pamela},
  year = 2001,
  pages = {500--517},
  publisher = {Springer},
  address = {Berlin, Heidelberg},
  doi = {10.1007/3-540-45251-6_29},
  isbn = {978-3-540-45251-5}
}

@inproceedings{friedmanPersistentLockfreeQueue2018,
  title = {A Persistent Lock-Free Queue for Non-Volatile Memory},
  booktitle = {Proceedings of the 23rd {{ACM SIGPLAN Symposium}} on {{Principles}} and {{Practice}} of {{Parallel Programming}}},
  author = {Friedman, Michal and Herlihy, Maurice and Marathe, Virendra and Petrank, Erez},
  year = 2018,
  month = feb,
  series = {{{PPoPP}} '18},
  pages = {28--40},
  publisher = {Association for Computing Machinery},
  address = {New York, NY, USA},
  doi = {10.1145/3178487.3178490},
  isbn = {978-1-4503-4982-6}
}

@inproceedings{fuWitcherSystematicCrash2021,
  title = {Witcher: {{Systematic Crash Consistency Testing}} for {{Non-Volatile Memory Key-Value Stores}}},
  shorttitle = {Witcher},
  booktitle = {Proceedings of the {{ACM SIGOPS}} 28th {{Symposium}} on {{Operating Systems Principles}}},
  author = {Fu, Xinwei and Kim, Wook-Hee and Shreepathi, Ajay Paddayuru and Ismail, Mohannad and Wadkar, Sunny and Lee, Dongyoon and Min, Changwoo},
  year = 2021,
  month = oct,
  series = {{{SOSP}} '21},
  pages = {100--115},
  publisher = {Association for Computing Machinery},
  address = {New York, NY, USA},
  doi = {10.1145/3477132.3483556},
  isbn = {978-1-4503-8709-5}
}

@inproceedings{gargICERobustFramework2014,
  title = {{{ICE}}:~{{A~Robust~Framework}}~for~{{Learning~Invariants}}},
  shorttitle = {{{ICE}}},
  booktitle = {Computer {{Aided Verification}}},
  author = {Garg, Pranav and L{\"o}ding, Christof and Madhusudan, P. and Neider, Daniel},
  editor = {Biere, Armin and Bloem, Roderick},
  year = 2014,
  series = {Lecture {{Notes}} in {{Computer Science}}},
  pages = {69--87},
  publisher = {Springer International Publishing},
  address = {Cham},
  doi = {10.1007/978-3-319-08867-9_5},
  isbn = {978-3-319-08867-9}
}

@article{gargLearningInvariantsUsing2016,
  title = {Learning Invariants Using Decision Trees and Implication Counterexamples},
  author = {Garg, Pranav and Neider, Daniel and Madhusudan, P. and Roth, Dan},
  year = 2016,
  month = jan,
  journal = {ACM SIGPLAN Notices},
  volume = {51},
  number = {1},
  pages = {499--512},
  issn = {0362-1340},
  doi = {10.1145/2914770.2837664}
}

@inproceedings{gencCraftyEfficientHTMcompatible2020,
  title = {Crafty: Efficient, {{HTM-compatible}} Persistent Transactions},
  shorttitle = {Crafty},
  booktitle = {Proceedings of the 41st {{ACM SIGPLAN Conference}} on {{Programming Language Design}} and {{Implementation}}},
  author = {Gen{\c c}, Kaan and Bond, Michael D. and Xu, Guoqing Harry},
  year = 2020,
  month = jun,
  series = {{{PLDI}} 2020},
  pages = {59--74},
  publisher = {Association for Computing Machinery},
  address = {New York, NY, USA},
  doi = {10.1145/3385412.3385991},
  isbn = {978-1-4503-7613-6}
}

@inproceedings{gogteRelaxedPersistOrdering2020,
  title = {Relaxed {{Persist Ordering Using Strand Persistency}}},
  booktitle = {2020 {{ACM}}/{{IEEE}} 47th {{Annual International Symposium}} on {{Computer Architecture}} ({{ISCA}})},
  author = {Gogte, Vaibhav and Wang, William and Diestelhorst, Stephan and Chen, Peter M. and Narayanasamy, Satish and Wenisch, Thomas F.},
  year = 2020,
  month = may,
  pages = {652--665},
  doi = {10.1109/ISCA45697.2020.00060}
}

@inproceedings{gorjiaraCheckingRobustnessWeak2022,
  title = {Checking Robustness to Weak Persistency Models},
  booktitle = {Proceedings of the 43rd {{ACM SIGPLAN International Conference}} on {{Programming Language Design}} and {{Implementation}}},
  author = {Gorjiara, Hamed and Luo, Weiyu and Lee, Alex and Xu, Guoqing Harry and Demsky, Brian},
  year = 2022,
  month = jun,
  series = {{{PLDI}} 2022},
  pages = {490--505},
  address = {New York, NY, USA},
  doi = {10.1145/3519939.3523723},
  isbn = {978-1-4503-9265-5}
}

@inproceedings{gorjiaraJaaruEfficientlyModel2021,
  title = {Jaaru: Efficiently Model Checking Persistent Memory Programs},
  shorttitle = {Jaaru},
  booktitle = {Proceedings of the 26th {{ACM International Conference}} on {{Architectural Support}} for {{Programming Languages}} and {{Operating Systems}}},
  author = {Gorjiara, Hamed and Xu, Guoqing Harry and Demsky, Brian},
  year = 2021,
  month = apr,
  series = {{{ASPLOS}} '21},
  pages = {415--428},
  publisher = {Association for Computing Machinery},
  address = {New York, NY, USA},
  doi = {10.1145/3445814.3446735},
  isbn = {978-1-4503-8317-2}
}

@inproceedings{hanDatadrivenRecurrentSet2023,
  title = {Data-Driven {{Recurrent Set Learning For Non-termination Analysis}}},
  booktitle = {2023 {{IEEE}}/{{ACM}} 45th {{International Conference}} on {{Software Engineering}} ({{ICSE}})},
  author = {Han, Zhilei and He, Fei},
  year = 2023,
  month = may,
  pages = {1303--1315},
  issn = {1558-1225},
  doi = {10.1109/ICSE48619.2023.00115}
}

@inproceedings{hanRobustnessVerificationChecking2025,
  title = {Robustness {{Verification}} for {{Checking Crash Consistency}} of {{Non-volatile Memory}}},
  booktitle = {Proceedings of the 30th {{ACM International Conference}} on {{Architectural Support}} for {{Programming Languages}} and {{Operating Systems}}, {{Volume}} 1},
  author = {Han, Zhilei and He, Fei},
  year = 2025,
  month = mar,
  series = {{{ASPLOS}} '25},
  pages = {955--969},
  publisher = {Association for Computing Machinery},
  address = {New York, NY, USA},
  doi = {10.1145/3669940.3707269},
  isbn = {979-8-4007-0698-1}
}

@inproceedings{heLearningBasedAssumeGuaranteeRegression2016,
  title = {Learning-{{Based Assume-Guarantee Regression Verification}}},
  booktitle = {Computer {{Aided Verification}}},
  author = {He, Fei and Mao, Shu and Wang, Bow-Yaw},
  editor = {Chaudhuri, Swarat and Farzan, Azadeh},
  year = 2016,
  series = {Lecture {{Notes}} in {{Computer Science}}},
  pages = {310--328},
  publisher = {Springer International Publishing},
  address = {Cham},
  doi = {10.1007/978-3-319-41528-4_17},
  isbn = {978-3-319-41528-4}
}

@inproceedings{heSatisfiabilityModuloOrdering2021,
  title = {Satisfiability modulo Ordering Consistency Theory for Multi-Threaded Program Verification},
  booktitle = {Proceedings of the 42nd {{ACM SIGPLAN International Conference}} on {{Programming Language Design}} and {{Implementation}}},
  author = {He, Fei and Sun, Zhihang and Fan, Hongyu},
  year = 2021,
  month = jun,
  series = {{{PLDI}} 2021},
  pages = {1264--1279},
  publisher = {Association for Computing Machinery},
  address = {New York, NY, USA},
  doi = {10.1145/3453483.3454108},
  isbn = {978-1-4503-8391-2}
}

@inproceedings{heSymbolicAssumeguaranteeReasoning2014,
  title = {Symbolic Assume-Guarantee Reasoning through {{BDD}} Learning},
  booktitle = {Proceedings of the 36th {{International Conference}} on {{Software Engineering}}},
  author = {He, Fei and Wang, Bow-Yaw and Yin, Liangze and Zhu, Lei},
  year = 2014,
  month = may,
  series = {{{ICSE}} 2014},
  pages = {1071--1082},
  publisher = {Association for Computing Machinery},
  address = {New York, NY, USA},
  doi = {10.1145/2568225.2568253},
  isbn = {978-1-4503-2756-5}
}

@inproceedings{hsuNVthreadsPracticalPersistence2017,
  title = {{{NVthreads}}: {{Practical Persistence}} for {{Multi-threaded Applications}}},
  shorttitle = {{{NVthreads}}},
  booktitle = {Proceedings of the {{Twelfth European Conference}} on {{Computer Systems}}},
  author = {Hsu, Terry Ching-Hsiang and Br{\"u}gner, Helge and Roy, Indrajit and Keeton, Kimberly and Eugster, Patrick},
  year = 2017,
  month = apr,
  series = {{{EuroSys}} '17},
  pages = {468--482},
  publisher = {Association for Computing Machinery},
  address = {New York, NY, USA},
  doi = {10.1145/3064176.3064204},
  isbn = {978-1-4503-4938-3}
}

@inproceedings{huangDiscoveringLikelyProgram2024,
  title = {Discovering {{Likely Program Invariants}} for {{Persistent Memory}}},
  booktitle = {Proceedings of the 39th {{IEEE}}/{{ACM International Conference}} on {{Automated Software Engineering}}},
  author = {Huang, Zunchen and Ravi, Srivatsan and Wang, Chao},
  year = 2024,
  month = oct,
  series = {{{ASE}} '24},
  pages = {1795--1807},
  publisher = {Association for Computing Machinery},
  address = {New York, NY, USA},
  doi = {10.1145/3691620.3695544},
  isbn = {979-8-4007-1248-7}
}

@inproceedings{inversoBoundedModelChecking2014,
  title = {Bounded {{Model Checking}} of {{Multi-threaded C Programs}} via {{Lazy Sequentialization}}},
  booktitle = {Computer {{Aided Verification}}},
  author = {Inverso, Omar and Tomasco, Ermenegildo and Fischer, Bernd and La Torre, Salvatore and Parlato, Gennaro},
  editor = {Biere, Armin and Bloem, Roderick},
  year = 2014,
  series = {Lecture {{Notes}} in {{Computer Science}}},
  pages = {585--602},
  publisher = {Springer International Publishing},
  address = {Cham},
  doi = {10.1007/978-3-319-08867-9_39},
  isbn = {978-3-319-08867-9}
}

@article{izraelevitzFailureAtomicPersistentMemory2016,
  title = {Failure-{{Atomic Persistent Memory Updates}} via {{JUSTDO Logging}}},
  author = {Izraelevitz, Joseph and Kelly, Terence and Kolli, Aasheesh},
  year = 2016,
  month = mar,
  journal = {ACM SIGARCH Computer Architecture News},
  volume = {44},
  number = {2},
  pages = {427--442},
  issn = {0163-5964},
  doi = {10.1145/2980024.2872410}
}

@inproceedings{izraelevitzLinearizabilityPersistentMemory2016,
  title = {Linearizability of {{Persistent Memory Objects Under}} a {{Full-System-Crash Failure Model}}},
  booktitle = {Distributed {{Computing}}},
  author = {Izraelevitz, Joseph and Mendes, Hammurabi and Scott, Michael L.},
  editor = {Gavoille, Cyril and Ilcinkas, David},
  year = 2016,
  pages = {313--327},
  publisher = {Springer},
  address = {Berlin, Heidelberg},
  doi = {10.1007/978-3-662-53426-7_23},
  isbn = {978-3-662-53426-7}
}

@inproceedings{jeongPMEMspecPersistentMemory2021,
  title = {{{PMEM-spec}}: Persistent Memory Speculation (Strict Persistency Can Trump Relaxed Persistency)},
  shorttitle = {{{PMEM-spec}}},
  booktitle = {Proceedings of the 26th {{ACM International Conference}} on {{Architectural Support}} for {{Programming Languages}} and {{Operating Systems}}},
  author = {Jeong, Jungi and Jung, Changhee},
  year = 2021,
  month = apr,
  series = {{{ASPLOS}} '21},
  pages = {517--529},
  publisher = {Association for Computing Machinery},
  address = {New York, NY, USA},
  doi = {10.1145/3445814.3446698},
  isbn = {978-1-4503-8317-2}
}

@inproceedings{kadekodiSplitFSReducingSoftware2019,
  title = {{{SplitFS}}: Reducing Software Overhead in File Systems for Persistent Memory},
  shorttitle = {{{SplitFS}}},
  booktitle = {Proceedings of the 27th {{ACM Symposium}} on {{Operating Systems Principles}}},
  author = {Kadekodi, Rohan and Lee, Se Kwon and Kashyap, Sanidhya and Kim, Taesoo and Kolli, Aasheesh and Chidambaram, Vijay},
  year = 2019,
  month = oct,
  series = {{{SOSP}} '19},
  pages = {494--508},
  publisher = {Association for Computing Machinery},
  address = {New York, NY, USA},
  doi = {10.1145/3341301.3359631},
  isbn = {978-1-4503-6873-5}
}

@article{khyzhaTamingX86TSOPersistency2021,
  title = {Taming X86-{{TSO}} Persistency},
  author = {Khyzha, Artem and Lahav, Ori},
  year = 2021,
  month = jan,
  journal = {Proceedings of the ACM on Programming Languages},
  volume = {5},
  number = {POPL},
  pages = {1--29},
  issn = {2475-1421},
  doi = {10.1145/3434328}
}

@article{krishnaLearningInvariantsUsing2015,
  title = {Learning {{Invariants}} Using {{Decision Trees}}},
  author = {Krishna, Siddharth and Puhrsch, Christian and Wies, Thomas},
  year = 2015,
  month = jan,
  journal = {arXiv:1501.04725 [cs]},
  eprint = {1501.04725},
  primaryclass = {cs},
  archiveprefix = {arXiv}
}

@inproceedings{kwonStrataCrossMedia2017,
  title = {Strata: {{A Cross Media File System}}},
  shorttitle = {Strata},
  booktitle = {Proceedings of the 26th {{Symposium}} on {{Operating Systems Principles}}},
  author = {Kwon, Youngjin and Fingler, Henrique and Hunt, Tyler and Peter, Simon and Witchel, Emmett and Anderson, Thomas},
  year = 2017,
  month = oct,
  series = {{{SOSP}} '17},
  pages = {460--477},
  publisher = {Association for Computing Machinery},
  address = {New York, NY, USA},
  doi = {10.1145/3132747.3132770},
  isbn = {978-1-4503-5085-3}
}

@inproceedings{lahavOwickiGriesReasoningWeak2015,
  title = {Owicki-{{Gries Reasoning}} for {{Weak Memory Models}}},
  booktitle = {Automata, {{Languages}}, and {{Programming}}},
  author = {Lahav, Ori and Vafeiadis, Viktor},
  editor = {Halld{\'o}rsson, Magn{\'u}s M. and Iwama, Kazuo and Kobayashi, Naoki and Speckmann, Bettina},
  year = 2015,
  pages = {311--323},
  publisher = {Springer},
  address = {Berlin, Heidelberg},
  doi = {10.1007/978-3-662-47666-6_25},
  isbn = {978-3-662-47666-6}
}

@article{lamportHowMakeMultiprocessor1979,
  title = {How to {{Make}} a {{Multiprocessor Computer That Correctly Executes Multiprocess Programs}}},
  author = {{Lamport}},
  year = 1979,
  month = sep,
  journal = {IEEE Transactions on Computers},
  volume = {C-28},
  number = {9},
  pages = {690--691},
  issn = {1557-9956},
  doi = {10.1109/TC.1979.1675439}
}

@inproceedings{lantzYatValidationFramework2014,
  title = {Yat: {{A}} Validation Framework for Persistent Memory Software},
  booktitle = {2014 {{USENIX}} Annual Technical Conference ({{USENIX ATC}} 14)},
  author = {Lantz, Philip and Dulloor, Subramanya and Kumar, Sanjay and Sankaran, Rajesh and Jackson, Jeff},
  year = 2014,
  month = jun,
  pages = {433--438},
  publisher = {USENIX Association},
  address = {Philadelphia, PA},
  isbn = {978-1-931971-10-2}
}

@inproceedings{liAutomaticLoopinvariantGeneration2017,
  title = {Automatic Loop-Invariant Generation Anc Refinement through Selective Sampling},
  booktitle = {2017 32nd {{IEEE}}/{{ACM International Conference}} on {{Automated Software Engineering}} ({{ASE}})},
  author = {Li, Jiaying and Sun, Jun and Li, Li and Le, Quang Loc and Lin, Shang-Wei},
  year = 2017,
  pages = {782--792},
  doi = {10.1109/ASE.2017.8115689}
}

@inproceedings{liuCrossFailureBugDetection2020,
  title = {Cross-{{Failure Bug Detection}} in {{Persistent Memory Programs}}},
  booktitle = {Proceedings of the {{Twenty-Fifth International Conference}} on {{Architectural Support}} for {{Programming Languages}} and {{Operating Systems}}},
  author = {Liu, Sihang and Seemakhupt, Korakit and Wei, Yizhou and Wenisch, Thomas and Kolli, Aasheesh and Khan, Samira},
  year = 2020,
  month = mar,
  series = {{{ASPLOS}} '20},
  pages = {1187--1202},
  publisher = {Association for Computing Machinery},
  address = {New York, NY, USA},
  doi = {10.1145/3373376.3378452},
  isbn = {978-1-4503-7102-5}
}

@inproceedings{liuIDOCompilerDirectedFailure2018,
  title = {{{iDO}}: {{Compiler-Directed Failure Atomicity}} for {{Nonvolatile Memory}}},
  shorttitle = {{{iDO}}},
  booktitle = {2018 51st {{Annual IEEE}}/{{ACM International Symposium}} on {{Microarchitecture}} ({{MICRO}})},
  author = {Liu, Qingrui and Izraelevitz, Joseph and Lee, Se Kwon and Scott, Michael L. and Noh, Sam H. and Jung, Changhee},
  year = 2018,
  month = oct,
  pages = {258--270},
  doi = {10.1109/MICRO.2018.00029}
}

@inproceedings{liuPMTestFastFlexible2019,
  title = {{{PMTest}}: {{A Fast}} and {{Flexible Testing Framework}} for {{Persistent Memory Programs}}},
  shorttitle = {{{PMTest}}},
  booktitle = {Proceedings of the {{Twenty-Fourth International Conference}} on {{Architectural Support}} for {{Programming Languages}} and {{Operating Systems}}},
  author = {Liu, Sihang and Wei, Yizhou and Zhao, Jishen and Kolli, Aasheesh and Khan, Samira},
  year = 2019,
  month = apr,
  series = {{{ASPLOS}} '19},
  pages = {411--425},
  publisher = {Association for Computing Machinery},
  address = {New York, NY, USA},
  doi = {10.1145/3297858.3304015},
  isbn = {978-1-4503-6240-5}
}

@inproceedings{marathePersistentMemcachedBringing2017,
  title = {Persistent Memcached: {{Bringing}} Legacy Code to {{Byte-Addressable}} Persistent Memory},
  booktitle = {9th {{USENIX}} Workshop on Hot Topics in Storage and File Systems ({{HotStorage}} 17)},
  author = {Marathe, Virendra J. and Seltzer, Margo and Byan, Steve and Harris, Tim},
  year = 2017,
  month = jul,
  publisher = {USENIX Association},
  address = {Santa Clara, CA}
}

@inproceedings{marmanisSMTBasedVerificationPersistency2023,
  title = {{{SMT-Based Verification}} of~{{Persistency Invariants}} of~{{Px86 Programs}}},
  booktitle = {Verified {{Software}}. {{Theories}}, {{Tools}} and {{Experiments}}.},
  author = {Marmanis, Iason and Vafeiadis, Viktor},
  editor = {Lal, Akash and Tonetta, Stefano},
  year = 2023,
  series = {Lecture {{Notes}} in {{Computer Science}}},
  pages = {92--110},
  publisher = {Springer International Publishing},
  address = {Cham},
  doi = {10.1007/978-3-031-25803-9_6},
  isbn = {978-3-031-25803-9}
}

@inproceedings{oliveiraHawkSetAutomaticApplicationAgnostic2025,
  title = {{{HawkSet}}: {{Automatic}}, {{Application-Agnostic}}, and {{Efficient Concurrent PM Bug Detection}}},
  shorttitle = {{{HawkSet}}},
  booktitle = {Proceedings of the {{Twentieth European Conference}} on {{Computer Systems}}},
  author = {Oliveira, Jo{\~a}o and Gon{\c c}alves, Jo{\~a}o and Matos, Miguel},
  year = 2025,
  month = mar,
  series = {{{EuroSys}} '25},
  pages = {1092--1108},
  publisher = {Association for Computing Machinery},
  address = {New York, NY, USA},
  doi = {10.1145/3689031.3717477},
  isbn = {979-8-4007-1196-1}
}

@inproceedings{ongaroFastCrashRecovery2011,
  title = {Fast Crash Recovery in {{RAMCloud}}},
  booktitle = {Proceedings of the {{Twenty-Third ACM Symposium}} on {{Operating Systems Principles}}},
  author = {Ongaro, Diego and Rumble, Stephen M. and Stutsman, Ryan and Ousterhout, John and Rosenblum, Mendel},
  year = 2011,
  month = oct,
  series = {{{SOSP}} '11},
  pages = {29--41},
  publisher = {Association for Computing Machinery},
  address = {New York, NY, USA},
  doi = {10.1145/2043556.2043560},
  isbn = {978-1-4503-0977-6}
}

@article{owickiAxiomaticProofTechnique1976,
  title = {An Axiomatic Proof Technique for Parallel Programs {{I}}},
  author = {Owicki, Susan and Gries, David},
  year = 1976,
  month = dec,
  journal = {Acta Informatica},
  volume = {6},
  number = {4},
  pages = {319--340},
  issn = {1432-0525},
  doi = {10.1007/BF00268134}
}

@article{pelleyMemoryPersistency2014,
  title = {Memory Persistency},
  author = {Pelley, Steven and Chen, Peter M. and Wenisch, Thomas F.},
  year = 2014,
  month = jun,
  journal = {ACM SIGARCH Computer Architecture News},
  volume = {42},
  number = {3},
  pages = {265--276},
  issn = {0163-5964},
  doi = {10.1145/2678373.2665712}
}

@book{quinlanC45ProgramsMachine1993,
  title = {C4.5: Programs for Machine Learning},
  shorttitle = {C4.5},
  author = {Quinlan, J. R.},
  year = 1993,
  series = {The {{Morgan Kaufmann}} Series in Machine Learning},
  publisher = {Morgan Kaufmann Publishers},
  address = {San Mateo, Calif},
  isbn = {978-1-55860-238-0},
  lccn = {Q325.5 .Q56 1993}
}

@article{raadExtendingIntelx86Consistency2022,
  title = {Extending {{Intel-x86}} Consistency and Persistency: Formalising the Semantics of {{Intel-x86}} Memory Types and Non-Temporal Stores},
  shorttitle = {Extending {{Intel-x86}} Consistency and Persistency},
  author = {Raad, Azalea and Maranget, Luc and Vafeiadis, Viktor},
  year = 2022,
  month = jan,
  journal = {Proceedings of the ACM on Programming Languages},
  volume = {6},
  number = {POPL},
  pages = {1--31},
  issn = {2475-1421},
  doi = {10.1145/3498683}
}

@article{raadPersistenceSemanticsWeak2018,
  title = {Persistence Semantics for Weak Memory: Integrating Epoch Persistency with the {{TSO}} Memory Model},
  shorttitle = {Persistence Semantics for Weak Memory},
  author = {Raad, Azalea and Vafeiadis, Viktor},
  year = 2018,
  month = oct,
  journal = {Proceedings of the ACM on Programming Languages},
  volume = {2},
  number = {OOPSLA},
  pages = {137:1--137:27},
  doi = {10.1145/3276507}
}

@article{raadPersistencySemanticsIntelx862020,
  title = {Persistency Semantics of the {{Intel-x86}} Architecture},
  author = {Raad, Azalea and Wickerson, John and Neiger, Gil and Vafeiadis, Viktor},
  year = 2020,
  month = jan,
  journal = {Proceedings of the ACM on Programming Languages},
  volume = {4},
  number = {POPL},
  pages = {11:1--11:31},
  doi = {10.1145/3371079}
}

@article{raadPersistentOwickiGriesReasoning2020,
  title = {Persistent {{Owicki-Gries}} Reasoning: A Program Logic for Reasoning about Persistent Programs on {{Intel-x86}}},
  shorttitle = {Persistent {{Owicki-Gries}} Reasoning},
  author = {Raad, Azalea and Lahav, Ori and Vafeiadis, Viktor},
  year = 2020,
  month = nov,
  journal = {Proc. ACM Program. Lang.},
  volume = {4},
  number = {OOPSLA},
  pages = {151:1--151:28},
  doi = {10.1145/3428219}
}

@article{raadWeakPersistencySemantics2019,
  title = {Weak Persistency Semantics from the Ground up: Formalising the Persistency Semantics of {{ARMv8}} and Transactional Models},
  shorttitle = {Weak Persistency Semantics from the Ground Up},
  author = {Raad, Azalea and Wickerson, John and Vafeiadis, Viktor},
  year = 2019,
  month = oct,
  journal = {Proceedings of the ACM on Programming Languages},
  volume = {3},
  number = {OOPSLA},
  pages = {135:1--135:27},
  doi = {10.1145/3360561}
}

@inproceedings{sharmaInterpolantsClassifiers2012,
  title = {Interpolants as {{Classifiers}}},
  booktitle = {Computer {{Aided Verification}}},
  author = {Sharma, Rahul and Nori, Aditya V. and Aiken, Alex},
  editor = {Madhusudan, P. and Seshia, Sanjit A.},
  year = 2012,
  pages = {71--87},
  publisher = {Springer},
  address = {Berlin, Heidelberg},
  doi = {10.1007/978-3-642-31424-7_11},
  isbn = {978-3-642-31424-7}
}

@inproceedings{siLearningLoopInvariants2018,
  title = {Learning {{Loop Invariants}} for {{Program Verification}}},
  booktitle = {Advances in {{Neural Information Processing Systems}}},
  author = {Si, Xujie and Dai, Hanjun and Raghothaman, Mukund and Naik, Mayur and Song, Le},
  year = 2018,
  volume = {31},
  publisher = {Curran Associates, Inc.}
}

@article{vindumSpireaMechanizedConcurrent2023,
  title = {Spirea: {{A Mechanized Concurrent Separation Logic}} for {{Weak Persistent Memory}}},
  shorttitle = {Spirea},
  author = {Vindum, Simon Friis and Birkedal, Lars},
  year = 2023,
  month = oct,
  journal = {Proceedings of the ACM on Programming Languages},
  volume = {7},
  number = {OOPSLA2},
  pages = {244:632--244:657},
  doi = {10.1145/3622820}
}

@inproceedings{xuDataDrivenLoopBound2022,
  title = {Data-{{Driven Loop Bound Learning}} for {{Termination Analysis}}},
  booktitle = {2022 {{IEEE}}/{{ACM}} 44th {{International Conference}} on {{Software Engineering}} ({{ICSE}})},
  author = {Xu, Rongchen and Chen, Jianhui and He, Fei},
  year = 2022,
  pages = {499--510},
  issn = {1558-1225},
  doi = {10.1145/3510003.3510220}
}

@inproceedings{xuIntervalCounterexamplesLoop2020,
  title = {Interval Counterexamples for Loop Invariant Learning},
  booktitle = {Proceedings of the 28th {{ACM Joint Meeting}} on {{European Software Engineering Conference}} and {{Symposium}} on the {{Foundations}} of {{Software Engineering}}},
  author = {Xu, Rongchen and He, Fei and Wang, Bow-Yaw},
  year = 2020,
  month = nov,
  series = {{{ESEC}}/{{FSE}} 2020},
  pages = {111--122},
  publisher = {Association for Computing Machinery},
  address = {New York, NY, USA},
  doi = {10.1145/3368089.3409752},
  isbn = {978-1-4503-7043-1}
}

@inproceedings{yaoLearningNonlinearLoop2020,
  title = {Learning Nonlinear Loop Invariants with Gated Continuous Logic Networks},
  booktitle = {Proceedings of the 41st {{ACM SIGPLAN Conference}} on {{Programming Language Design}} and {{Implementation}}},
  author = {Yao, Jianan and Ryan, Gabriel and Wong, Justin and Jana, Suman and Gu, Ronghui},
  year = 2020,
  month = jun,
  series = {{{PLDI}} 2020},
  pages = {106--120},
  publisher = {Association for Computing Machinery},
  address = {New York, NY, USA},
  doi = {10.1145/3385412.3385986},
  isbn = {978-1-4503-7613-6}
}

@article{zhuOctopusRDMAEnabledDistributed2021,
  title = {Octopus+: {{An RDMA-Enabled Distributed Persistent Memory File System}}},
  shorttitle = {Octopus+},
  author = {Zhu, Bohong and Chen, Youmin and Wang, Qing and Lu, Youyou and Shu, Jiwu},
  year = 2021,
  month = aug,
  journal = {ACM Transactions on Storage},
  volume = {17},
  number = {3},
  pages = {19:1--19:25},
  issn = {1553-3077},
  doi = {10.1145/3448418}
}

@article{zurielEfficientLockfreeDurable2019,
  title = {Efficient Lock-Free Durable Sets},
  author = {Zuriel, Yoav and Friedman, Michal and Sheffi, Gali and Cohen, Nachshon and Petrank, Erez},
  year = 2019,
  month = oct,
  journal = {Proc. ACM Program. Lang.},
  volume = {3},
  number = {OOPSLA},
  pages = {128:1--128:26},
  doi = {10.1145/3360554}
}

% \appendix
% \input{appendix.tex}

\end{document}